\documentclass[amsmath, amssymb, aps, preprint, nofootinbib]{revtex4-2}

\usepackage{graphicx}
\usepackage{bm}
\usepackage{color}
\usepackage{tabularx}
\usepackage{amsfonts}
\usepackage{dsfont}
\usepackage{multirow}
\usepackage{booktabs}
\usepackage{array}
\usepackage{comment}
\usepackage{hyperref}
\usepackage{float}
\usepackage{epstopdf}
\usepackage{subcaption}
\usepackage{placeins}
\begin{document}
	
	\title{Neutron star within chiral SU(3) hadronic mean field model: Impact of scalar-cut potential and anisotropic pressure}
	
\author{Priyanshi}
	\email{priyanshig2099@gmail.com}
	\affiliation{Department of Physics, Dr. B R Ambedkar National Institute of Technology, 
		Jalandhar -- 144008, Punjab, India}

\author{Arvind Kumar}
	\email{kumara@nitj.ac.in}
	\affiliation{Department of Physics, Dr. B R Ambedkar National Institute of Technology, 
		Jalandhar -- 144008, Punjab, India}
	
	\begin{abstract}
		The macroscopic properties of neutron stars are managed by microscopic interaction of dense matter and the support of pressure against gravitational collapse. We investigate the individual and combined influence of scalar-cut potential and pressure anisotropy on neutron stars properties within the framework of the chiral SU(3) hadronic mean field model. The equation of state (EoS) is constructed at zero temperature under charge-neutrality and $\beta$-equilibrium conditions including nucleons, hyperons, and $\Delta$ resonance. The standard $\sigma$-cut scheme is extended to incorporate the contributions of the scalar fields $\sigma$, $\zeta$ and $\delta$ through the baryon effective mass as scalar-cut potential. The obtained EoSs are employed to solve the modified Tolman–Oppenheimer–Volkoff equations incorporating pressure anisotropy through the Bowers–Liang formalism, to analyze the resulting mass–radius relations, tidal Love number, dimensionless tidal deformability, and redshift. Inclusion of additional baryons generally soften the EoS and reduce the maximum mass, whereas the scalar-cut potential stiffens the EoS for high density by restricting scalar field evolution. Both mechanisms increase the maximum supported mass but they produce contrasting effects on the tidal response. The scalar-cut potential increases the dimensionless tidal deformability, whereas increasing the anisotropy parameter reduces it. This reduction is governed by the inhibition of the quadrupolar tidal Love number, despite an increase in the stellar radius. These findings highlight the importance of jointly examining mass–radius relations and tidal observables to distinguish the effects of high-density EoS stiffening from those of anisotropic pressure support in neutron stars.
	\end{abstract}
	
	\maketitle
	
	\newpage

\section{\label{intro}Introduction}
Neutron stars are compact astrophysical objects characterized by extremely high densities and strong gravitational fields, making them ideal laboratories for studying the behavior of matter under conditions that cannot be reproduced in terrestrial experiments. Their central density can exceed several times nuclear saturation density, where it is expected that matter may contain exotic particles as additional degrees of freedom including hyperons, and $\Delta$ resonances \cite{glendenning2012compact, Lattimer:2004pg, Weber:2004kj}. The internal structure and stability of neutron stars are determined by the equation of state (EoS), which is governed by the composition of dense matter and the strong interaction. The EoS of neutron star matter can be constrained by nuclear theory at low densities, perturbative quantum chromodynamics (pQCD) at sufficiently high densities, and astrophysical observations \cite{Hebeler:2010jx,Hebeler:2013nza,Kurkela:2014vha}. Understanding these interactions is therefore essential for connecting microscopic nuclear physics with macroscopic astrophysical observations. 

Advances in multimessenger astronomy have significantly improved constraints on neutron star properties \cite{Capano:2019eae,Dietrich:2020efo,Landry:2020vaw,Al-Mamun:2020vzu}. In particular, the detection of the binary neutron star merger GW170817 by the LIGO–Virgo Collaboration revolutionized multimessenger astronomy and opened new avenues for studying dense matter \cite{LIGOScientific:2017vwq, Essick:2019ldf}. The tidal information from GW170817 was subsequently used to constrain the model employed to study dense matter \cite{Capano:2019eae}. The combined detection of gravitational waves and electromagnetic counterparts from this event provided complementary insights into the properties of compact objects. In addition, precise mass--radius measurements inferred from the NICER mission for PSR J0030+0451 and PSR J0740+6620,together with precise radio timing measurements
of the masses of PSR J1614$-$2230 and PSR J0740+6620, have imposed stringent constraints on the EoS of dense matter \cite{Riley:2019yda, Miller:2019cac, Miller:2021qha, Vinciguerra:2023qxq, Dittmann:2024mbo, Salmi:2024aum, Demorest:2010bx,NANOGrav:2019jur}. Collectively, these observations have placed constraints on neutron-star masses, radii, and tidal deformability $\Lambda$, the latter being closely related to the tidal Love number $k_2$ \cite{Bauswein:2017vtn, Hinderer:2009ca, Postnikov:2010yn,De:2018uhw}. Important details regarding the internal structure of neutron stars and the stiffness of the EoS are encoded in these parameters. 

Most descriptions of neutron-star structure assume isotropic pressure,	 which might not hold at very high density. In realistic astrophysical scenarios, several physical effects can lead to deviations from this idealized assumption. Within neutron stars, pressure anisotropy may arise from physical phenomena including strong interactions and phase transitions \cite{Ruderman:1972aj, kippenhahn1990stellar}. In self-gravitating systems, anisotropy may arise through different mechanisms depending on the density regime. For instance, in low-density systems such as galaxies, Jeans formalism describes how anisotropy arises from non-uniform particle velocity distributions \cite{binney2011galactic}. Even when individual components behave as ideal fluids, rotation and multi-fluid compositions can also successfully create anisotropic pressure \cite{Mak:2001eb, Tsoubelis:1988owc, DiPrisco:1997tw}. The high-density environment inside neutron stars introduces additional sources of anisotropy that are absent in simpler systems. Additionally, phase transitions, superfluidity, superconductivity, or the existence of a solid core can cause pressure anisotropy in high density regions, such as the interior of neutron stars \cite{Herrera:1997plx}. Strong magnetic fields and viscosity effects could also play a role, especially when neutrino trapping is involved. Therefore, the tangential pressure and radial pressure might not be equal in such situations. The internal structure and overall characteristics of neutron stars can be changed by this pressure difference known as anisotropy. Motivated by these considerations, the present work investigates the impact of pressure anisotropy on neutron-star properties.

Several phenomenological prescriptions have been developed to investigate pressure anisotropy in compact stars, like the Horvat model, relate anisotropy to physical quantities within the star \cite{Horvat:2010xf}, Bowers-Liang (BL) model \cite{Bowers:1974tgi}, the Doneva–Yazadjiev (DY) model \cite{Doneva:2012rd}, Herrera Barreto model \cite{Herrera:2013fja} adopt a parametrized prescription in order to include anisotropy. Early studies demonstrated that pressure anisotropy can significantly influence stellar structure, while several exact anisotropic stellar solutions were also constructed \cite{Harko:2002pxr, Dev:2000gt,Chaisi:2005rb,Raposo:2018rjn}. The impact of anisotropy on neutron-star equilibrium configurations, oscillation properties, tidal deformability, rotational dynamics, and stability has continued to receive considerable attention in recent years \cite{Becerra:2024wku, Ray:2023mak, Lopes:2024wfk}. These investigations demonstrate that pressure anisotropy can significantly influence the macroscopic properties and observable characteristics of neutron stars. Parametrized anisotropy prescriptions therefore offer a useful framework for systematically studying such effects without specifying their underlying microscopic origin. Because of their ease of use and adaptability, these parametrized methods are frequently employed to explore anisotropic effects in a controlled and methodical manner. However, the properties of dense matter are strongly influenced by in-medium interactions among baryons. Therefore, a theoretical framework that consistently takes these in-medium effects into account is necessary for an accurate description of neutron star matter.

Chiral symmetry based models have been widely used to investigate the EoS of dense matter and neutron star properties. A number of studies have explored the influence of hyperons, $\Delta$ resonances, EoS, and properties of neutron stars under constraint from multimessenger observation, including gravitational-wave measurements \cite{Malik:2024qjw, Clevinger:2022xzl, Kumar:2025rxj, Motornenko:2019arp}. Despite these investigations, most studies have assumed isotropic pressure. Although pressure anisotropy has been widely examined using relativistic mean-field models, its influence within the chiral SU(3) hadronic mean field framework remains comparatively unexplored. In particular, the combined effects of pressure anisotropy with scalar field evolution on neutron-star properties have not been systematically investigated. While the density-dependent behavior of the scalar fields influences the stiffness of the EoS through modifications of the baryon effective masses, pressure anisotropy alters the hydrostatic equilibrium of neutron stars. A combined investigation of these effects is therefore important for understanding their structural and tidal properties.

In this context, chiral symmetry-based effective models provide a effective framework to characterize strongly interacting matter under extreme conditions. Specifically, a unifying framework for describing baryons as degrees of freedom interacting through scalar and vector meson fields is provided by the chiral SU(3) hadronic mean field model \cite{Papazoglou:1998vr, Papazoglou:1997uw, Hanauske:1999ga}. The scalar meson fields are responsible for generating the effective baryon masses and the stiffness of EoS, thereby capturing essential in-medium modifications of hadronic properties. It is observed that the incorporation of additional degrees of freedom results in an EoS softening, which consequently reduces the maximum mass \cite{Schaffner-Bielich:2008zws, Schaffner-Bielich:2007eva, Weissenborn:2011ut, Drago:2014oja,Schulze:2011zza,Vidana:2010ip}. To address this issue, Maslov et al. introduced the $\sigma$-cut prescription as a mechanism to stiffen the EoS at supranuclear densities \cite{Maslov:2015lma,Maslov:2015msa}. This prescription introduces an additional contribution to the effective potential, which becomes significant beyond a prescribed threshold and suppresses the further evolution of the scalar field. Consequently, the reduction in the in-medium baryon effective masses is restricted,
leading to a stiffer EoS at high densities. An appropriate choice of the cut parameter allows modifications of the high-density EoS without significantly affecting nuclear matter properties around saturation density. In the present work, this prescription is extended to incorporate the dependence on the scalar-isoscalars ($\sigma$) and ($\zeta$) and the scalar-isovector field ($\delta$) through the baryon effective mass. We refer to this prescription as the scalar-cut potential. On the other hand, vector meson fields govern the repulsive interactions between baryons and play a crucial role in determining the stiffness of the EoS. A significant advantage of this model is its natural inclusion of the nucleons, hyperons, and $\Delta$ resonances, making it particularly suitable for investigating dense matter relevant to neutron star interiors where multiple degrees of freedom are expected to emerge at supranuclear density \cite{Schaffner:1995th, Drago:2014oja, Drago:2018nzf}. 

In the present work, we investigate the influence of scalar-cut mechanism and pressure anisotropy on neutron-star properties within the framework of the chiral SU(3) hadronic mean-field model. The EoS is constructed by considering a composition of nucleons, hyperons, and $\Delta$ resonances under the constraints of charge neutrality and $\beta$-equilibrium, which are essential conditions for matter in neutron star interiors \cite{Dexheimer:2009hi}. To systematically investigate the influence of pressure anisotropy on neutron star structure, we adopt the phenomenological Bowers–Liang (BL) model, which introduces a controlled difference between the radial and tangential pressure components. This model enables us to explore how deviations from isotropic pressure influence the equilibrium configuration of compact stars. Using the constructed EoS, we solve the Tolman–Oppenheimer–Volkoff (TOV) equations to obtain the mass–radius relationship of neutron stars under different anisotropic conditions. In addition, we calculate the corresponding tidal deformability $\Lambda$ and love number $k_2$, which are key quantities constrained by recent gravitational wave observations. Therefore, studying the combined effects of the scalar-cut mechanism and pressure anisotropy provides a useful framework for examining the interplay between high-density matter interactions and stellar structure. Within the chiral SU(3) hadronic mean-field model, this approach enables a systematic investigation of how modifications to the scalar sector and anisotropic pressure influence the EoS and observable neutron-star properties. The remainder of this paper is organized as follows. In Sec.~\ref{method}, we present the theoretical framework adopted in this work. The chiral SU(3) hadronic mean field model is described in Sec.~\ref{sec:chmf}, while the anisotropic stellar structure equations are discussed in Sec.~\ref{sec:tov}. The results and discussion are presented in Sec.~\ref{Results}, and the conclusions are summarized in Sec.~\ref{conc}.

\section{\label{method} Methodology }
\subsection{\label{sec:chmf}Chiral SU(3) Hadronic Mean Field Model}

In this section, we discuss the theoretical framework adopted to study the EoS of neutron star matter with anisotropic pressure. The EoS is constructed of charged neutral and $\beta$-equilibrium hadronic matter within the chiral SU(3) hadronic mean field model. This model is applicable in the non-perturbative regime of QCD developed to describe matter composed of baryons and mesons under the constraints of chiral symmetry and has been extensively employed to explore hypernuclei, finite nuclei, QCD phase diagram, neutron star matter under extreme conditions \cite{Zschiesche:1999gf, Papazoglou:1998vr, Dexheimer:2009hi, Mishra:2009bp}. The effective Lagrangian of the model is given by
\begin{equation}
	\label{L}
	\mathcal{L} 
	= \mathcal{L}_{\text{kin}} +  \mathcal{L}_{{BW}} +
	\mathcal{L}_{0}+ \mathcal{L}_{\text{vec}} + \mathcal{L}_{\text{SB}} +\mathcal{L}_{{l}}. 
\end{equation}
% The mass term for baryons is obtained through their interactions with the scalar mesons $\sigma$, $\zeta$ and $\delta$ fields which cause a splitting of masses between baryons of different isospin, and vector mesons $\omega$, $\rho$ and $\phi$ provide a repulsive interaction
The term $\mathcal{L}_{kin}$ includes the kinetic energy terms for different particles. The interaction term $\mathcal{L}_{BW}$ describes the coupling of baryons with scalar and vector mesons. The scalar mesons provide effective baryon mass and vector mesons are the reason for the repulsion among the baryons. $\mathcal{L}_{0}$ represents the meson-meson interaction term which includes spontaneous chiral symmetry breaking term, while $\mathcal{L}_{\text{vec}}$ reproduces the vector meson mass through the interactions with the scalar mesons and contains the self-interaction terms. The explicit symmetry-breaking term, $\mathcal{L}_{SB}$, accounts for explicit chiral symmetry breaking and the nonzero masses of the pseudoscalar mesons and $\mathcal{L}_{{l}}$ contains free lepton Lagrangian density as required to study compact star properties.

To investigate the properties of dense hadronic matter, we employ the mean-field approximation, in which the mesonic field operators are replaced by their expectation values, thereby neglecting quantum fluctuations. This approximation provides a self-consistent description of strongly interacting matter at high baryon densities and is widely employed in relativistic hadronic models \cite{Serot:1997xg}. The term $\mathcal{L}_{BW}$ in the Eq.(\ref{L}) describing the coupling of baryons with scalar and vector mesons is defined as
\begin{equation}
	\label{BW}
	\mathcal{L}_{BW}=-\sum_i \bar{\psi}_i[m_i^*+g_{\omega i} \gamma_0 \omega+g_{\rho i} \gamma_0 I_{3i} \rho+g_{\phi i} \gamma_0 \phi] \psi_i.
\end{equation}
The summation in the above equation extends over the octet baryons and $\Delta$ resonances. ${\psi}_i$ is the baryonic field and $g_{\omega i}$, $g_{\rho i}$ and $g_{\phi i}$ are the coupling constants associated with the vector fields $\omega$, $\rho$, $\phi$. The third component of isospin is represented by $I_{3i}$ in above equation. The quantity $m_i^*$ is the effective baryon mass generated through its coupling to the scalar meson fields $\sigma$, $\zeta$, and $\delta$ with corresponding coupling constants $g_{\sigma i}$, $g_{\zeta i}$, and $g_{\delta i}$ respectively. The isovector scalar field $\delta$ further induces mass splitting among baryons belonging to the same isospin multiplet in asymmetric matter through relation  
\begin{equation}
	m_i^*=-\left(g_{\sigma i} \sigma+g_{\zeta i} \zeta+g_{\delta i} I_{3i} \delta\right)+ m_{i0}.
	\label{mass_B}
\end{equation}
The parameter $m_{i0}$ is adjusted to reproduce the vacuum masses of the baryons, while the scalar meson fields generate the density-dependent effective masses through their couplings to the baryons. The term $\mathcal{L}_0$ appearing in Eq. (\ref{L}) is expressed as
\begin{align}
	\label{eq_L0}
	&&\mathcal{L}_0 =-\frac{1}{2} k_0 \chi^2\left(\sigma^2+\delta^2+\zeta^2\right)+k_1\left(\sigma^2+\delta^2+\zeta^2\right)^2 +k_2\left(\frac{\sigma^4}{2}+\frac{\delta^4}{2}+3 \sigma^2 \delta^2+\zeta^4\right)\nonumber\\
	&&+k_3 \chi \zeta\left(\sigma^2-\delta^2\right)-k_4 \chi^4-\frac{1}{4} \chi^4 \ln \frac{\chi^4}{\chi_0^4}+\frac{d}{3} \chi^4 \ln \left(\frac{\left(\sigma^2-\delta^2\right) \zeta}{\sigma_0^2 \zeta_0}\right) ,
\end{align}
where $\sigma_0$, $\zeta_0$, and $\chi_0$ denote the vacuum expectation values of the corresponding meson fields $\sigma$, $\zeta$, and $\chi$. The explicit chiral symmetry-breaking contribution, $\mathcal{L}_{\rm SB}$, is given by
\begin{equation}
	\label{eq_LSB}
	\mathcal{L}_{S B} =-\left(\frac{\chi}{\chi_0}\right)^2\left[m_\pi^2 f_\pi \sigma+\left(\sqrt{2} m_K^2 f_K-\frac{1}{\sqrt{2}} m_\pi^2 f_\pi\right) \zeta\right] ,
\end{equation}
where $m_\pi, m_K$ denote pion and kaon masses and $f_\pi, f_K$ are corresponding decay constants. The term $\mathcal{L}_{\rm vec}$ reproduces the vector meson mass and contains self interaction term which is defined as
\begin{equation}
	\label{eq_Lvec}
	\mathcal{L}_{\rm vec} =\mathcal{L}_{\rm vec}^{m}+\mathcal{L}_{\rm vec}^{\rm SI}\ 
	=\frac{1}{2}\frac{\chi^2}{\chi_0^2}m_{\rm V}^2\mathrm{Tr}({V}_\mu{V}^\mu)+\mathcal{L}_{\rm vec}^{\rm SI}\ .
\end{equation}
In Eq.~(\ref{eq_Lvec}), the quadratic mass term couples the vector mesons to the scalar dilaton field $\chi$, while the self-interaction term contributes to the density dependence of vector-mediated repulsion \cite{Dexheimer:2008ax}.In the present work, we adopt the vector-meson self-interaction of the form
$\mathcal{L}_{\rm vec}^{\rm SI}=2g_4\,\mathrm{Tr}(V^4)$,
where $V$ represents the vector-meson matrix and $g_4$
governs the strength of the nonlinear vector interactions. In the mean-field approximation, the full vector-meson contribution is given by

\begin{equation}
	\label{eq:L_vec}
	\begin{aligned}
		\mathcal{L}_{\rm vec}=\frac{1}{2}\left(m_\omega^2\omega^2+m_\phi^2\phi^2+m_\rho^2\rho^2\right)\frac{\chi^2}{\chi_0^2}
		+g_4
		\left(\omega^4+6\omega^2\rho^2+\rho^4+2\phi^4\right).
	\end{aligned}
\end{equation}
The last term of Eq. (\ref{L}) stands for free leptons can be described as 
\begin{equation}
	{\mathcal{L}}_{l} =\sum_{l}\overline{\psi}_l[i\gamma^{\mu}\partial_{\mu}-m_l]\psi_l ,
\end{equation}
in which $\psi_l$ is the leptonic field with mass $m_l$ \cite{Papazoglou:1998vr,Sulaksono:2014wna}. To account for the high-density modification of the scalar sector, we
adopt the $\sigma$-cut prescription of Maslov et al.~\cite{Maslov:2015lma} and introduces scalar-cut potential $U_{\rm cut}$ within chiral SU(3) hadronic mean field model. This potential incorporates the dependence on the scalar fields $\sigma$, $\zeta$, and $\delta$. It restricts the evolution of the scalar sector at high densities, thereby suppressing the further reduction of the baryon effective masses and stiffening the EoS. The resulting Lagrangian density is given by
\begin{equation}
	\label{L_Ucut}
	\mathcal{L} 
	= \mathcal{L}_{\text{kin}} +  \mathcal{L}_{{BW}} +
	\mathcal{L}_{0}+ \mathcal{L}_{\text{vec}} + \mathcal{L}_{\text{SB}} +\mathcal{L}_{l} - U_{cut}.  
\end{equation}
The $U_{cut}$ has logarithmic form as 
\begin{equation} 
	U_{cut} = \alpha \ln [ 1 + \exp\{\beta(f-f_{s,core})\}],
\end{equation} 
where $\alpha$ = $m_{\pi}^{4}$ and $\beta$ = 120, $f = 1 - m^*_i / m_i$ \cite{Maslov:2015lma}. The factor $f_{s,core}$ is a free parameter and we take $f_{s,core}$ = 0.4 for our calculation. Under the mean-field approximation, thermodynamic potential per unit volume, $\frac{\Omega}{V}$ at zero temperature in the chiral SU(3) model is given by the equation \cite{Hanauske:1999ga}
\begin{equation}
	\label{gp}
	\begin{aligned}
		\frac{\Omega}{V}
		&= -\sum_{i}\frac{\gamma_i}{(2\pi)^3}
		\int d^3k\left[E_i^*(k)-\mu_i^*\right]
		-\frac{1}{3}\sum_{l}\frac{1}{\pi^2}
		\int\frac{k^4\,dk}{\sqrt{k^2+m_l^2}} \\
		&\quad -\mathcal{L}_{\rm vec}
		-\mathcal{L}_{0}
		-\mathcal{L}_{\rm SB}
		-\mathcal{V}_{\rm vac}+ U_{cut} ,
	\end{aligned}
\end{equation}
where the index $i$ and $l$ used for baryons and leptons respectively, and $\gamma_i$ is the spin degeneracy, the effective energy of single particle represented by \(E_i^*(k) = \sqrt{k^2 + m_i^{*2}}\) and $\mu_i^*$ is the effective chemical potential,  \(\mu_i^* = \mu_i - g_{\omega i} \omega - g_{\phi i} \phi - g_{\rho i} I_{3i} \rho\). The chemical potential $\mu_i$ can be expressed in terms of baryon, isospin, and strangeness  chemical potentials, $\mu_B$, $\mu_I$ and $\mu_S$, through the relation \( \mu_i = B_i \mu_B + I_{3i} \mu_I + S_i \mu_S \). The baryon and strangeness quantum numbers are represented as $B_i$  and $S_i$. In Eq. (\ref{gp}), the term $\mathcal{V}_{\rm vac}$, vacuum contribution is subtracted to ensure zero vacuum energy.

The thermodynamic potential $\frac{\Omega}{V}$ is minimized with respect to the mesonic fields $\sigma$, $\zeta$, $\delta$, $\chi$, $\omega$, $\rho$, $\phi$ in order to obtain the coupled equation of motion through relation 
\begin{eqnarray}
	\frac{\partial \Omega}{\partial \sigma} = 
	\frac{\partial \Omega}{\partial \zeta} =
	\frac{\partial \Omega}{\partial \delta} =
	\frac{\partial \Omega}{\partial \chi} =
	\frac{\partial \Omega}{\partial \omega} =
	\frac{\partial \Omega}{\partial \rho}  =
	\frac{\partial \Omega}{\partial \phi}  =
	0,
	\label{eq:therm_min1}
\end{eqnarray} 
which are as follows,
\begin{align}
	&\begin{aligned}
		&k_0\chi^2\sigma-4 k_1\left(\sigma^2+\zeta^2+\delta^2\right)\sigma
		-2 k_2\left(\sigma^3+3\sigma\delta^2\right) -2 k_3\chi\sigma\zeta -\frac{d}{3}\chi^4\left(\frac{2\sigma}{\sigma^2-\delta^2}\right) \\
		&\quad 
		+\frac{\chi^2}{\chi_0^2}m_\pi^2 f_\pi
		+\frac{\partial U_{cut}}{\partial\sigma}
		=\sum_i g_{\sigma i}\rho_i^s ,
	\end{aligned}\label{Eq_sigma_eq1}\\[1ex]
	&\begin{aligned}
		&k_0\chi^2\zeta-4 k_1\left(\sigma^2+\zeta^2+\delta^2\right)\zeta
		-4 k_2\zeta^3-k_3\chi\left(\sigma^2-\delta^2\right) -\frac{d}{3}\frac{\chi^4}{\zeta} \\
		&\quad +\left(\frac{\chi}{\chi_0}\right)^2
		\left[\sqrt{2}m_K^2 f_K-\frac{1}{\sqrt{2}}m_\pi^2 f_\pi\right]
		+\frac{\partial U_{cut}}{\partial\zeta}
		=\sum_i g_{\zeta i}\rho_i^s ,
	\end{aligned}\label{Eq_zeta11}\\[1ex]
	&\begin{aligned}
		&k_0\chi^2\delta-4 k_1\left(\sigma^2+\zeta^2+\delta^2\right)\delta
		-2 k_2\left(\delta^3+3\delta\sigma^2\right) +2 k_3\chi\delta\zeta +\frac{d}{3}\chi^4\left(\frac{2\delta}{\sigma^2-\delta^2}\right) \\
		&\quad +\frac{\partial U_{cut}}{\partial\delta}
		=\sum_i g_{\delta i}I_{3i}\rho_i^s ,
	\end{aligned}\label{Eq_delta}\\[1ex]
	&\begin{aligned}
		&k_0\chi\left(\sigma^2+\zeta^2+\delta^2\right)
		-k_3\left(\sigma^2-\delta^2\right)\zeta +\left[4 k_4+1+\ln\frac{\chi^4}{\chi_0^4}
		-\frac{4d}{3}\ln\left(\frac{(\sigma^2-\delta^2)\zeta}{\sigma_0^2\zeta_0}\right)\right]\chi^3 \\
		&\quad +\frac{2\chi}{\chi_0^2}
		\left[m_\pi^2 f_\pi\sigma+\left(\sqrt{2}m_K^2 f_K-\frac{1}{\sqrt{2}}m_\pi^2 f_\pi\right)\zeta\right]  -\frac{\chi}{\chi_0^2}
		\left(m_\omega^2\omega^2+m_\rho^2\rho^2+m_\phi^2\phi^2\right)=0,  \\
	\end{aligned}\label{Eq_chi}\\[1ex]
	&\frac{\chi^2}{\chi_0^2}\left(m_\omega^2\omega\right)
	+4g_4\omega^3+12g_4\omega\rho^2
	=\sum_i g_{\omega i}\rho_i^v ,\label{Eq_omega_field}\\[1ex]
	&\frac{\chi^2}{\chi_0^2}\left(m_\rho^2\rho\right)
	+4g_4\rho^3+12g_4\omega^2\rho
	=\sum_i g_{\rho i}I_{3i}\rho_i^v ,\label{Eq_rho_field}\\[1ex]
	&\frac{\chi^2}{\chi_0^2}\left(m_\phi^2\phi\right)
	+8g_4\phi^3=\sum_i g_{\phi_i}\rho_i^v .\label{Eq_phi_field}
\end{align}
The coupled mean-field equations are solved self-consistently at each baryon density by imposing the conditions of charge neutrality and chemical equilibrium under weak interactions \cite{glendenning2012compact, Weber:2004kj, Issifu:2023qyi}. For cold, neutrino-free neutron-star matter, the chemical equilibrium 
conditions among different baryonic and leptonic species are given by
\begin{equation}
	\begin{aligned}
		\mu_{\Delta^{0}} &= \mu_{\Sigma^{0}} = \mu_{\Xi^{0}} = \mu_{\Lambda} = \mu_{n} = \mu_{B^{0}}, \quad
		\mu_{B^-} = \mu_{B^{0}} + \mu_{l}, \\
		\mu_{B^+} &= \mu_{B^{0}} - \mu_{l}, \quad
		\mu_{B^{++}} = \mu_{B^{0}} - 2\mu_{l}, \quad
		\mu_{e^-} = \mu_{\mu^-}.
		\label{Eq_beta_equillibrium}
	\end{aligned} 
\end{equation} 
Here, $B$ denotes baryon species while the superscript represents the charge over it. The charge neutrality condition requires that the total electric charge density vanishes, $\displaystyle \sum_{i} q_{i}\rho_{i} = 0$, where $q_{i}$ and $\rho_{i}$ denote the electric charge and number density of the i-th particle species, respectively.
The vector and scalar densities of baryons at zero temperature are given by 
\begin{equation}
	\rho_i^{v} = \gamma_i \int_0^{k_{f,i}} \frac{d^3k}{(2\pi)^3} 
	%	= \gamma_i \int_0^{k_{f,i}} \frac{k^2}{2\pi^2} dk
	= \frac{\gamma_i k_{f,i}^3}{6\pi^2},
	\label{eq:vector_density}
\end{equation}
and
\begin{equation}
	\rho_i^{s} = \gamma_i \int_0^{k_{f,i}} \frac{d^3k}{(2\pi)^3} \frac{m_i^*}{E_i^*(k)} 
	= \frac{\gamma_i m_i^*}{4\pi^2} 
	\left[ k_{f,i} E_{f,i}^* - m_i^{*2} \ln\left(\frac{k_{f,i} + E_{f,i}^*}{m_i^*}\right) \right].
	\label{eq:scalar_density}
\end{equation}
In the above equation, $k_{f,i}$ represents Fermi momentum and the total baryonic density is $\rho_B = \displaystyle \sum_{i} \rho^v_i$. Using the thermodynamic potential obtained from the mean-field approximation, the macroscopic thermodynamic properties of dense matter can be evaluated self-consistently. In the zero-temperature limit, the pressure $P$, energy density $\epsilon$, and binding energy per nucleon $E/A$ are determined through the standard thermodynamic relations
\begin{equation}
	P = {-\frac{\Omega}{V}} ,
\end{equation}
\begin{equation}
	\epsilon= \frac{\Omega}{V} + \sum_{i} \mu_{i} \rho_{i} + \sum_{l} \mu_{l} \rho_{l},
\end{equation}
\begin{equation}
	E/A=\frac{\epsilon}{\rho_B}-m_N .
\end{equation}
The vacuum nucleon mass is subtracted from the energy per nucleon when calculating the binding energy. The symmetry energy $E_{sym}$ of nuclear matter is defined as second derivative of energy per nucleon $E/A$ with respect to isospin asymmetry parameter $\alpha$ as follows \cite{Hassaneen:2010zz,Rahmansyah:2020gar, Hornick:2018kfi, Burgio:2020fom, Shanahan:2016pla}
\begin{equation}
	E_{\rm sym}(\rho)
	=
	\frac{1}{2}
	\left[
	\frac{\partial^2 E/A(\rho_B,\alpha)}
	{\partial \alpha^2}
	\right]_{\alpha=0},
\end{equation}
where the asymmetry parameter is defined as, $\alpha=(\rho_n-\rho_p)/2\rho_B$, the symmetry energy may be approximated by the difference between the binding energy per nucleon of pure neutron matter and symmetric nuclear matter. The incompressibility coefficient $K$ and skewness parameter $J$, which characterize the second and third-order density dependence of the energy per nucleon around saturation density, are defined as \cite{Cai:2011zn,Zhang:2018vrx}
\begin{equation}
	K = 9\rho_0^2
	\left.\frac{d^2 E/A(\rho_B)}{d\rho_B^2}\right|_{\rho_B=\rho_0}
	\qquad \text{and} \qquad
	J = 27\rho_0^3
	\left.\frac{d^3 E/A(\rho_B)}{d\rho_B^3}\right|_{\rho_B=\rho_0},
	\label{eq:KJ}
\end{equation}
respectively. The density dependence of the symmetry energy is commonly characterized by its slope parameter $L$ and curvature parameter $K_{\rm sym}$ at saturation density, given by \cite{Basu:2009vz, Zhang:2018vrx}
\begin{equation}
	L = 3\rho_0
	\left.\frac{dE_{\rm sym}(\rho_B)}{d\rho_B}\right|_{\rho_B=\rho_0}
	\qquad \text{and} \qquad
	K_{\rm sym} = 9\rho_0^2
	\left.\frac{d^2E_{\rm sym}(\rho_B)}{d\rho_B^2}\right|_{\rho_B=\rho_0}.
	\label{eq:LKsym}
\end{equation}

These quantities provide important constraints on the behavior of nuclear matter around saturation density and are closely related to the properties of neutron-rich matter encountered in neutron stars \cite{Steiner:2005jma,Dutra:2014qga}. At saturation density the model yields the binding energy per nucleon of $-16$ MeV, while $K$ and $J$ are fixed to $285.08$ MeV and $221.37$ MeV, symmetry energy of $E_{\rm sym}=31.89$ MeV, a slope parameter of $L=74.17$ MeV, and a symmetry-energy curvature of $K_{\rm sym}=-66.96$ MeV. These values lie within the empirical ranges quoted here, $E_{\rm sym}=31.7\pm3.2$ MeV, $L=58.7\pm28.1$ MeV, and $-400\leq K_{\rm sym}\leq100$ MeV \cite{Dutra:2012mb, Oertel:2016bki, Li:2013ola, Li:2017nna, Cai:2014kya, Tews:2016jhi}, respectively. The empirical saturation properties of nuclear matter are reasonably constrained by both terrestrial experiments and astrophysical observations \cite{Baldo:2016jhp}. The resulting pressure and energy density are used to construct the EoS, which serves as the input for solving the TOV equations under isotropic and anisotropic conditions.

\subsection{\label{sec:tov} Anisotropic Stellar Structure}

The EoS obtained using chiral model serves as the input for determining the properties of neutron stars. For a non-rotating, spherically symmetric configuration, the stellar structure is governed by the TOV equations derived from Einstein's field equations \cite{Tolman:1939jz, Oppenheimer:1939ne, glendenning2012compact}. In the presence of pressure anisotropy, where the radial pressure $P$ differs from the tangential pressure $P_t$, the standard TOV equations acquire an additional anisotropic force term defined as \cite{Doneva:2012rd,Bowers:1974tgi,Biswas:2019gkw, Pretel:2020xuo}

\begin{equation}
	\frac{dP}{dr} = - \frac{G}{r^2} \frac{(\epsilon +P)(m+4\pi r^3 P)}{(1-\frac{2Gm}{r})}  + \frac{2\sigma}{r} ,
\end{equation}
\begin{equation}  
	\frac{dm}{dr} = 4\pi r^2\epsilon . \end{equation} 
In the above equation, the gravitational constant is denoted by $G$, $m$  is the mass enveloped corresponding to radius $r$, $\epsilon $ and $P$ are energy density and pressure respectively, obtained from the model EoS described in the previous subsection, and $\sigma$ is the anisotropic parameter defined as, $ \sigma= P_t - P $. To incorporate pressure anisotropy, we employ the widely used BL phenomenological model.
This approach introduces anisotropy through dimensionless anisotropic strength $\lambda_{BL}$, while the isotropic limit is recovered for ($\lambda_{BL} = 0$) corresponding to $ P_t = P $.  The anisotropic stress in the BL model is given by \cite{Bowers:1974tgi}

\[
\sigma_{BL} = \frac{G\lambda_{BL}}{3} \frac{(\epsilon+P)(\epsilon+3P)}{(1-\frac{2Gm}{r})}r^2  .
\]
In addition to the mass--radius relation, recent gravitational-wave observations have established tidal deformability as an important probe of the dense-matter EoS \cite{Flanagan:2007ix,Binnington:2009bb,Damour:2009vw}. The tidal response of a neutron star to an external quadrupolar gravitational field is characterized by $k_2$, which can be determined by solving the first-order differential equation governing the metric perturbation function $y(r)$ \cite{Hinderer:2007mb, Hinderer:2009ca, Postnikov:2010yn, Das:2022ell}.

\begin{equation}
	\label{dy}
	r \frac{d y(r)}{dr} + y(r)^2 + y(r)\,F(r) + r^2 Q(r) = 0,
\end{equation}
where the functions $F(r)$ and $Q(r)$ are defined as
\begin{equation}
	F(r) = \frac{r - 4\pi G r^3 (\epsilon - P)}{r - 2Gm(r)},
\end{equation}
\begin{equation}
	\begin{aligned}
		Q(r) ={}&
		\frac{
			4\pi G\left[
			4\epsilon + 8P
			+\frac{
				(\epsilon+P)\left(1+\partial\epsilon/\partial P\right)
			}{
				1+d\sigma_{\mathrm{BL}}/dP
			}
			+4\sigma_{\mathrm{BL}}
			\right]
			-\dfrac{6}{r^2}
		}{
			1-\frac{2Gm(r)}{r}
		}\\[6pt]
		&-4\left[
		\frac{
			G\left(m(r)+4\pi r^3P\right)
		}{
			r\left(r-2Gm(r)\right)
		}
		\right]^2.
	\end{aligned}
	\label{eq:Q_anisotropic}
\end{equation}
We solve Eq. (\ref{dy}) with TOV equations simultaneously, where the initial value of $y$ is $y(0) = 2$ \cite{Postnikov:2010yn, Lopes:2024wfk}. The value of the perturbation function at the surface, $y(R)\equiv y_R$, together with the compactness $C=GM/R$,  determines $k_2$ through relation \cite{Hinderer:2007mb, Hinderer:2009ca} 
\begin{eqnarray}
	k_2 &=& \frac{8C^5}{5}(1 - 2C)^2 \left[ 2C(y_R - 1) - y_R + 2 \right]  \nonumber \\
	&\times& \Bigg\{
	2C \left[ 6 - 3y_R + 3C(5y_R - 8) + C^2(26 - 22y_R) \right] 
	+ 2C \left[ C^3(6y_R - 4) + 4C^4(1 + y_R) \right]   \nonumber \\
	&-& 3(1 - 2C)^2 \left[ 2 - y_R + 2C(y_R - 1) \right] \ln\bigg(\frac{1}{1 - 2C}\bigg)
	\Bigg\}^{-1}.
\end{eqnarray}
Here, $k_2$ is directly related to $\Lambda$, a quantity that characterizes the extent to which a neutron star is deformed in the gravitational field of its companion, through relation
\begin{equation}
	\Lambda = \frac{2}{3} \frac{k_2}{C^5}.
\end{equation}
The effects of anisotropy on these observables are investigated using the BL model within the chiral SU(3) hadronic model. The gravitational redshift is another important observable that provides information about the shift in the frequency of photons emitted from the stellar surface as they propagate to a distant observer. For a static, spherically symmetric star, the surface gravitational redshift is expressed as $Z=\left(1-\frac{2GM}{R}\right)^{-1/2}-1$, which directly depends on the compactness and therefore, provides an additional probe of the EoS, and pressure anisotropy.

\section{\label{Results}Results and Discussion}

\subsection{Equation of State and Properties of Isotropic Neutron Stars}

We first investigate the properties of dense hadronic matter and the
resulting neutron star observables within the chiral SU(3) hadronic
mean-field model under isotropic conditions. The influence of
different baryonic degrees of freedom, including hyperons and
$\Delta$ resonances, on the composition and equation of state of
$\beta$-equilibrated and charge-neutral matter is examined.
The resulting EoSs are employed to investigate the structural
and tidal properties of neutron stars. These results serve as
a reference for the subsequent investigation of the effects of
pressure anisotropy. The model parameters used in the present calculations are summarized in Table \ref{tab:para} including the meson self-interaction parameters, the
scalar and vector baryon--meson couplings, and the vacuum masses of the mesons and baryons. The vacuum expectation values of the scalar fields $\sigma$ and $\zeta$ are determined in terms of the pion and kaon decay constants, $f_{\pi}$ and $f_K$, through the relations $\sigma_0=-f_{\pi}$ and $\zeta_0=\frac{f_{\pi}}{\sqrt{2}}-\sqrt{2}f_K$, respectively. In Table \ref{tab:para}, $m_i$ denotes the vacuum mass of the respective particle species, whereas $U_i$ represents the optical potential of baryon species $i$. Hypernuclear data provide empirical constraints on the hyperon–meson coupling strengths. These couplings influence the high-density equation of state and thereby affect the maximum mass of
neutron stars containing hyperons \cite{vanDalen:2014mqa,Fortin:2017cvt}. 

\begin{table}
	\centering
	\small
	\resizebox{\textwidth}{!}{%
		\begin{tabular}{|c|c|c|c|c|c|c|c|}
			\hline
			$k_0$ & $k_1$ & $k_2$ & $k_3$ & $k_4$ & $d$ & $g_4$ &  $g_{\sigma_N}$\\ 
			\hline
			2.37 & 1.39 & -5.54 & -2.65 & -0.22 & 0.06 & $(2.47)^4$ &  9.83  \\ 
			\hline
			
			$ f_\pi $ (MeV)  &  $ f_K $ (MeV) & $m_\pi$ (MeV) & $m_K$ (MeV) & $m_\omega$ (MeV) & $m_\rho$ (MeV) & $m_\phi$ (MeV)  & $\sigma_0$ (MeV) 
			\\ 
			\hline
			93.30 & 122 & 139 & 498  & 780.56 &761.06 & 1019 & -93.30   \\ 
			\hline
			
			$\zeta_0$ (MeV)  & $\chi_0$ (MeV) &  $m_N$  (MeV)  & $m_\Sigma$  (MeV)  & $m_\Lambda$  (MeV)  & $m_\Xi$  (MeV) & $m_{\Delta} $ (MeV) &  $U_N$ (MeV)
			\\ 
			\hline
			-106.56 &  401.93 & 937.13 & 1189 & 1110.7 & 1310.1 & 1232.9 & -69.47 \\ 
			\hline
			
			$U_\Sigma$ (MeV) & $U_\Lambda$ (MeV)& $U_\Xi$(MeV) & $U_{\Delta}$(MeV) & $g_{\zeta_N}$   & $g_{\delta_N}$ & $g_{\omega_N}$ & $g_{\phi_N}$  \\ 
			\hline
			34.98 & -31.48 & -22.57 & -73.63 &  -1.22 & 2.34 & 11.96 & 0 \\ 
			\hline
			
			$g_{\sigma_\Sigma}$  & $g_{\zeta_\Sigma}$ & $g_{\delta_\Sigma}$ & $g_{\omega_\Sigma}$ &  $g_{\rho_\Sigma}$ & $g_{\phi_\Sigma}$ & $g_{\sigma_\Lambda}$ & $g_{\zeta_\Lambda}$\\ 
			\hline
			6.13 & 5.80 & 6.79 & 7.97 & 7.97 &-5.63 & 5.31 & 5.8 \\ 
			\hline
			
			$g_{\delta_\Lambda}$ & $g_{\omega_\Lambda}$ & $g_{\rho_\Lambda}$ & $g_{\phi_\Lambda}$ & $g_{\sigma_\Xi}$ & $g_{\zeta_\Xi}$ & $g_{\delta_\Xi}$ & $g_{\omega_\Xi}$  \\
			\hline
			0 & 7.97 & 0 & -5.63 & 3.68 & 9.14 & 2.36 & 3.98 \\ 
			\hline
			
			$g_{\rho_\Xi}$ & $g_{\phi_\Xi}$ & $g_{\sigma_\Delta}$ & $g_{\zeta_\Delta}$ & $g_{\delta_\Delta}$ & $g_{\omega_\Delta}$& $g_{\rho_\Delta}$ & $g_{\phi_\Delta}$  \\ 
			\hline
			3.98 & -11.27 & 10.87 & 2.03 & 2.34 & 10.16 & 10.16 & 0 \\ 
			\hline
			
		\end{tabular}%
	}
	\caption{\raggedright The list of parameters used in the present work \cite{Dexheimer:2008ax, Cruz-Camacho:2024odu}.}
	\label{tab:para}
\end{table}

\begin{figure}[htbp]
	\centering
	
	\begin{subfigure}{0.49\textwidth}
		\centering
		\includegraphics[width=\textwidth]
		{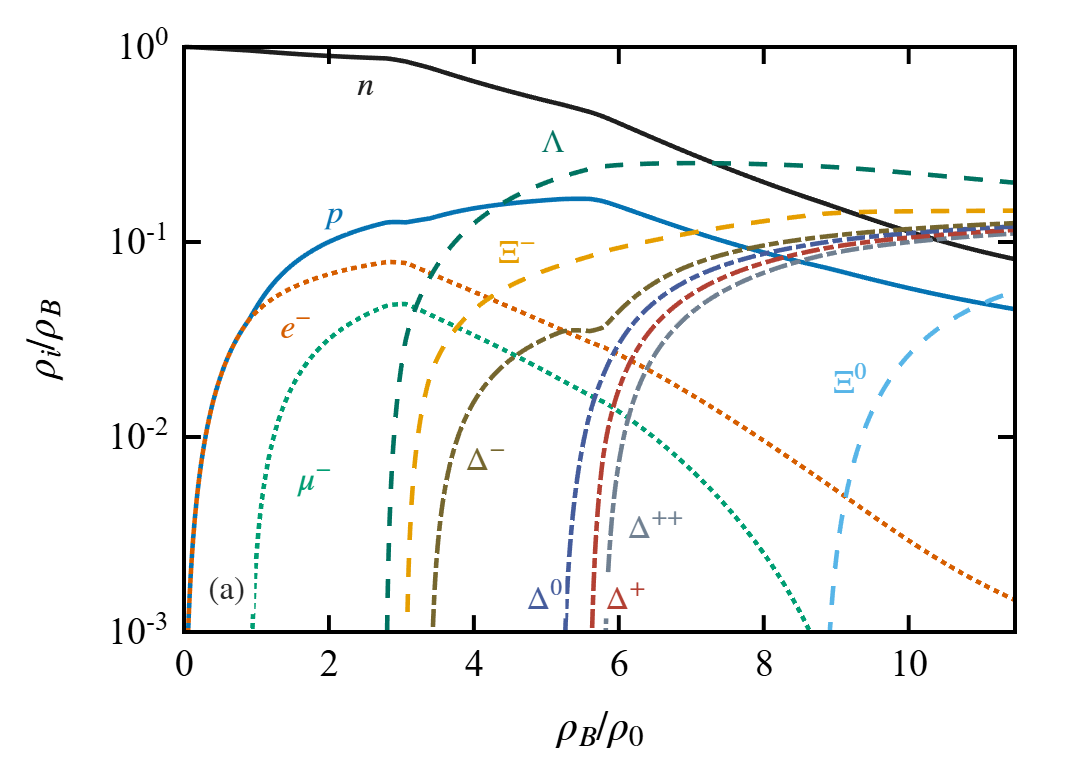}
		\label{fig:pop_without_sigmacut}
	\end{subfigure}
	\hfill
	\begin{subfigure}{0.5\textwidth}
		\centering
		\includegraphics[width=\textwidth]
		{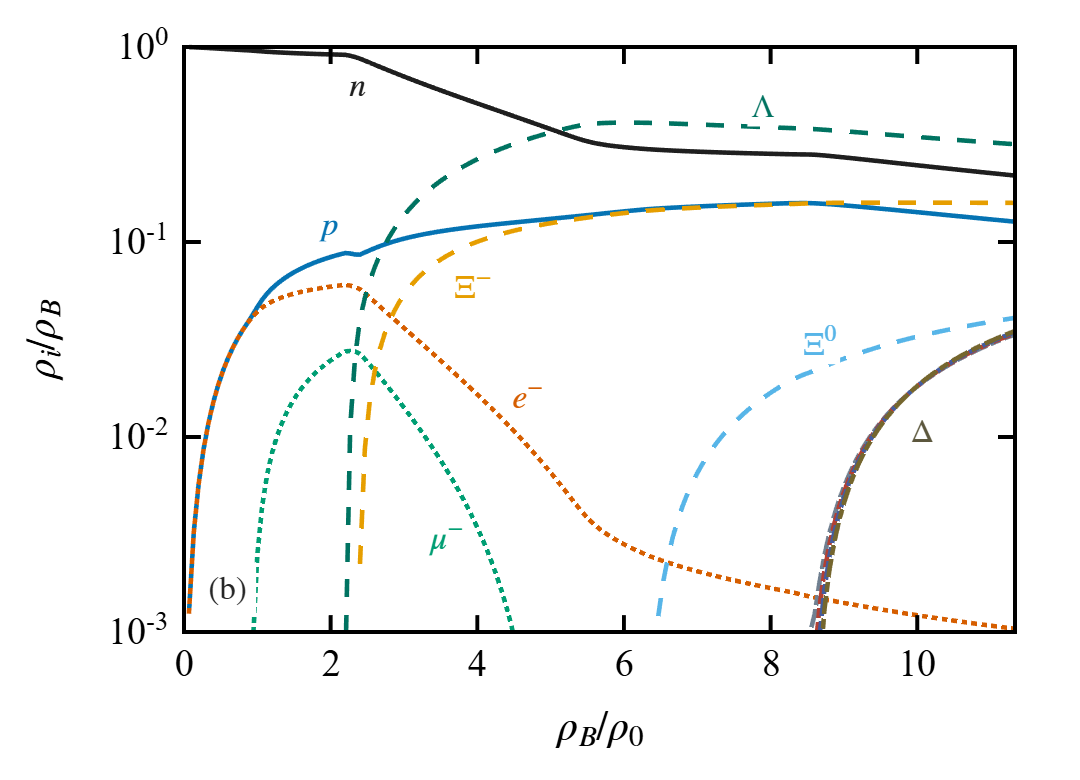}
		\label{fig:pop_with_sigmacut}
	\end{subfigure}
	
	\caption{\raggedright Particle population, $\rho_i/\rho_B$ as a function of normalized
		baryon density, $\rho_B/\rho_0$, (a) without the scalar-cut potential
		and (b) with the scalar-cut potential.}
	\label{fig:population}
\end{figure}

Figure \ref{fig:population} illustrates the particle population as a function of normalized baryon density, considering both the cases without and with the scalar-cut potential. The particle composition provides insight into the density-dependent appearance of different baryonic species and the corresponding redistribution of particle densities in neutron star matter. At low densities, the matter is predominantly composed of neutrons, with a smaller contribution from protons and leptons, as required by charge neutrality and beta equilibrium \cite{Vidana:2002rg}. The appearance of additional particles modifies the relative abundances of the existing species and influences the composition of matter at supranuclear densities. A comparison of the two panels in Fig. \ref{fig:population}(a) and (b) demonstrates the role of the scalar-cut potential in determining the particle composition at high densities. A significant shift in the onset of $\Delta$ resonance is observed, as in the presence of scalar-cut potential the onset shifts to the higher baryonic density. Also, shift in leptons can be clearly seen which is associated with the charge neutrality condition. As, in Fig. \ref{fig:population}(a) earlier emergence of $\Delta^+$ and $\Delta^{++}$ introduces the additional positive charge, which is partially compensated by the leptons. While in Fig. \ref{fig:population}(b) the scalar-cut delays the appearance of $\Delta$ resonance and leptons suppressed earlier, which may therefore be associated with the redistribution of electric charge. By modifying the behavior of the scalar mean field, the scalar-cut can affect the effective masses of baryons and, consequently, their chemical potentials and threshold densities, is important for understanding the density dependence of the EoS, since the composition and interactions of the constituent particles jointly determine the pressure and energy density of neutron star matter.

\begin{figure}[htbp]
	\centering
	
	\begin{subfigure}{0.32\textwidth}
		\centering
		\includegraphics[width=\textwidth]
		{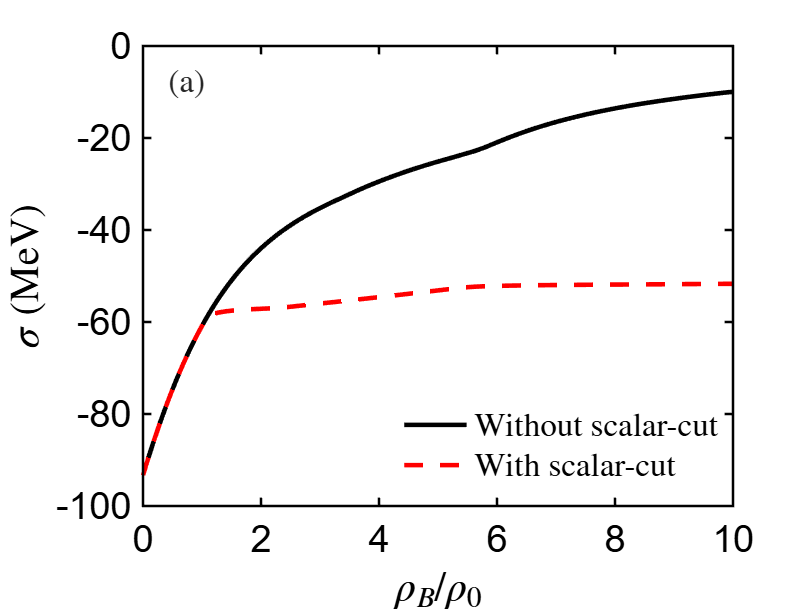}
		\label{fig:sigma}
	\end{subfigure}
	\hfill
	\begin{subfigure}{0.32\textwidth}
		\centering
		\includegraphics[width=\textwidth]
		{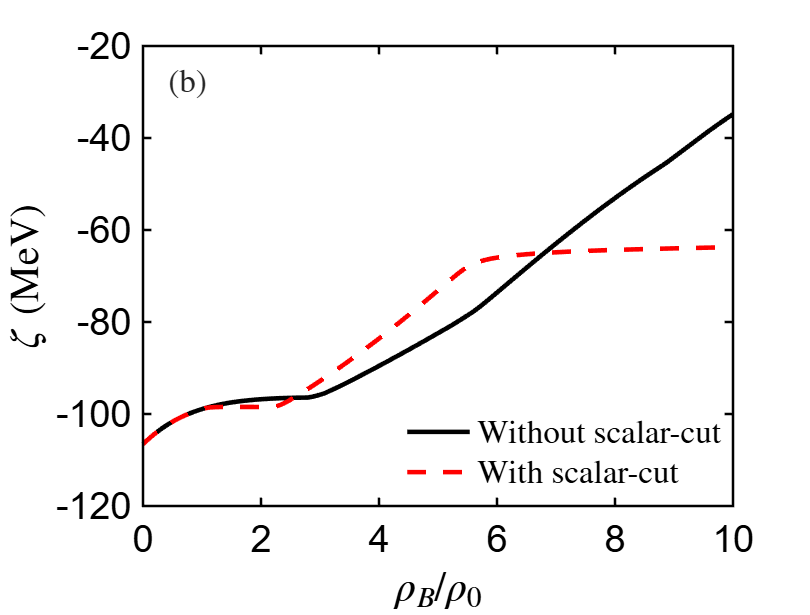}
		\label{fig:zeta}
	\end{subfigure}
	\hfill
	\begin{subfigure}{0.32\textwidth}
		\centering
		\includegraphics[width=\textwidth]
		{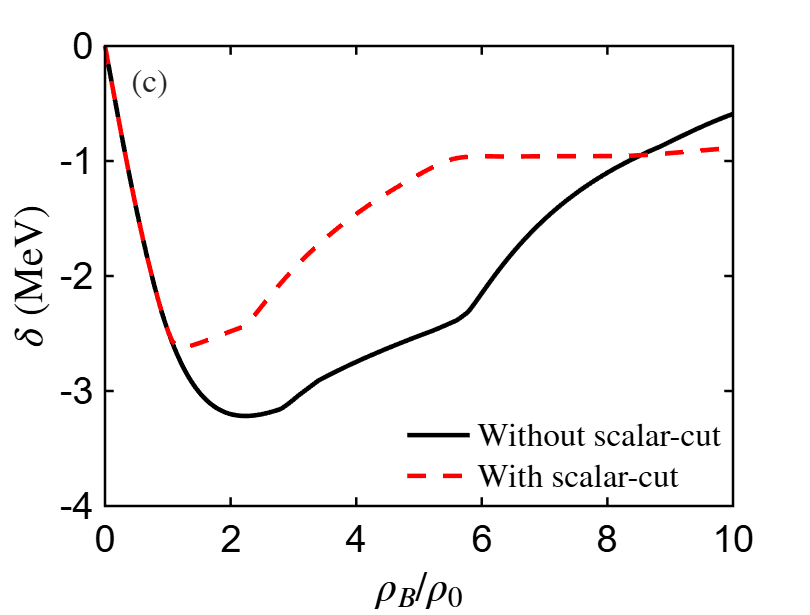}
		\label{fig:delta}
	\end{subfigure}
	
	\caption{\raggedright Density dependence of the scalar mean fields, comparing
		calculations without and
		with the scalar-cut potential. Panels (a), (b), and (c)
		show the $\sigma$, $\zeta$, and $\delta$ fields, respectively for the matter with nucleons, hyperons and $\Delta$ resonance ($N+Y+\Delta$).}
	\label{fig:scalar}
\end{figure}

The variation of the scalar mean fields with baryon density is shown in Fig.~\ref{fig:scalar}.  In the absence of the scalar-cut potential, the $\sigma$ field increases from its negative vacuum expectation value towards zero with increasing baryon density. The inclusion of the scalar-cut significantly suppresses this evolution beyond $\rho_B/\rho_0 = 1$, causing the field to approach a nearly constant value at higher densities. This difference indicates that the scalar-cut strongly modifies the density dependence of the scalar field. These changes in the scalar fields can influence the effective masses of the baryons and, consequently, the density at which different particle species appear in neutron star matter. Therefore, the differences observed, are relevant for understanding the changes in particle composition and the resulting EoS. The scalar field $\zeta$ is associated with the strangeness governs an important part of the in-medium mass modification of strange baryons, the distinct changes in the slope of Fig.~\ref{fig:scalar}(b) is directly associated with the emergence of the strange particle. Since the scalar-cut potential incorporates the dependence on the $\zeta$ field through the baryon effective mass, its inclusion modifies the density evolution of this field, as illustrated in Fig.~\ref{fig:scalar}(b). Fig.~\ref{fig:scalar}(c) shows density dependence of isovector $\delta$ field. Through the term $-g_{\delta i}I_{3i}\delta$ in the effective mass, it contributes to the mass splitting between members of the same isospin multiplet, such as neutrons and protons. The differences between the two curves therefore indicate a change in this contribution to the mass splitting when the scalar-cut is included.

\begin{figure}[htbp]
	\centering
	
	\begin{subfigure}[t]{0.48\textwidth}
		\vspace{0pt}
		\centering
		\includegraphics[width=\textwidth]
		{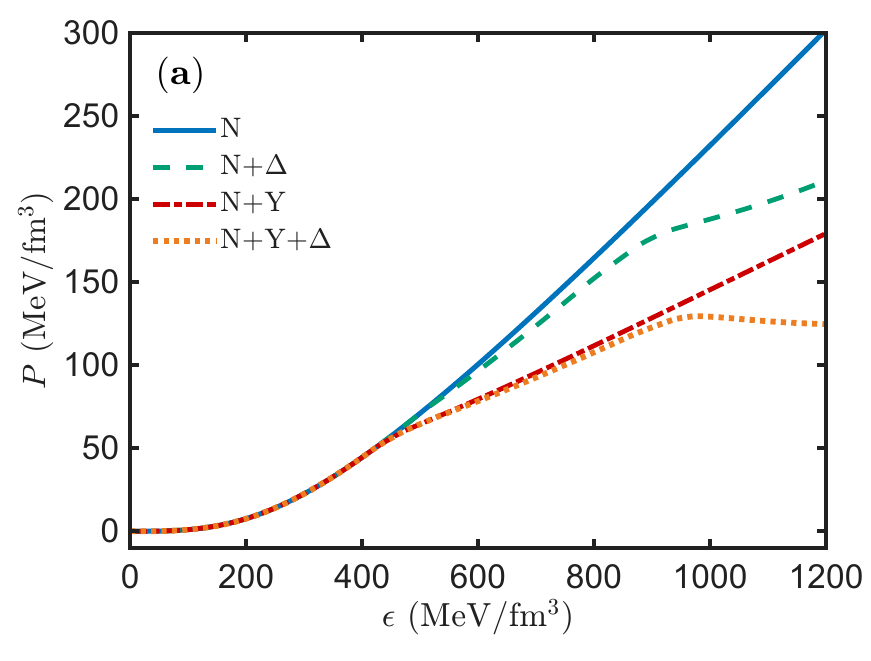}
		\label{fig:eos_without_sigma}
	\end{subfigure}
	\hfill
	\begin{subfigure}[t]{0.48\textwidth}
		\vspace{0pt}
		\centering
		\includegraphics[width=\textwidth]
		{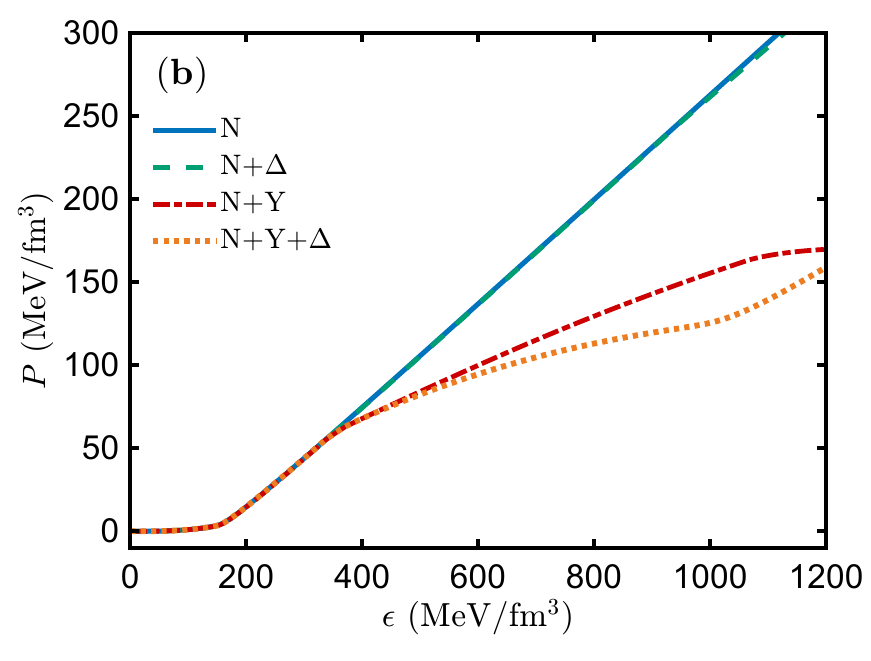}
		\label{fig:eos_with_sigma}
	\end{subfigure}
	
	\caption{\raggedright Pressure as a function of energy density for
		nucleonic matter ($N$), nucleonic matter with $\Delta$
		resonances ($N+\Delta$), nucleons with hyperonic matter ($N+Y$), and nucleonic matter with hyperons and $\Delta$ resonance ($N+Y+\Delta$)
		(a) without the scalar-cut potential and
		(b) with the scalar-cut potential.}
	\label{fig:eos}
\end{figure}

Figure~\ref{fig:eos} shows the pressure $P$ as a function of the energy density $\epsilon$ for four particle compositions: purely nucleonic matter ($N$), nucleonic matter with $\Delta$ resonances ($N+\Delta$), nucleonic matter with hyperons ($N+Y$), and nucleonic matter containing both hyperons and $\Delta$ resonances ($N+\Delta+Y$). Similar comparisons of the EoSs for different particle compositions have been presented in Refs.~\cite{Vidana:2019zuz,Vidana:2018bdi,Drago:2014oja}. In the absence of the scalar-cut, the nucleonic equation of state is the stiffest among the cases considered, with pressure increasing more rapidly at high energy densities. The inclusion of $\Delta$ resonances reduces the pressure compared with purely nucleonic matter. A further reduction is observed when hyperons are included, and the lowest pressure is obtained for matter containing both hyperons and $\Delta$ resonances. On the right panel scalar-cut potential enhancing the stiffness of dense matter \cite{Maslov:2015lma}. It shows that the nucleonic ($N$) and nucleonic matter with $\Delta$ resonances ($N+\Delta$) EoS remain nearly indistinguishable over the energy-density range considered. This behavior can be understood in terms of the delayed onset of $\Delta$ resonances \cite{Sedrakian:2022kgj}. As indicated by the particle population results, the inclusion of the scalar-cut shifts the appearance of $\Delta$ resonances toward higher baryon densities, thereby suppressing their contribution to the EoS over a substantial density range. Consequently, the additional softening associated with these degrees of freedom becomes considerably less pronounced. The indistinguishable difference between the EoS of $N+Y$ and $N+\Delta+Y$ has the same reason too. Overall, the comparison indicates that the effect of the scalar-cut potential on the EoS depends on the particle composition.

\begin{figure}[htbp]
	\centering
	
	\begin{subfigure}{0.48\textwidth}
		\centering
		\includegraphics[width=\textwidth]
		{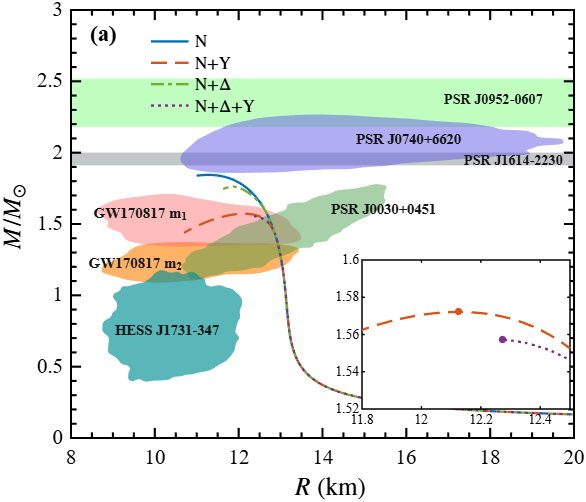}
		\label{fig:mr_without_sigma}
	\end{subfigure}
	\hfill
	\begin{subfigure}{0.48\textwidth}
		\centering
		\includegraphics[width=\textwidth]
		{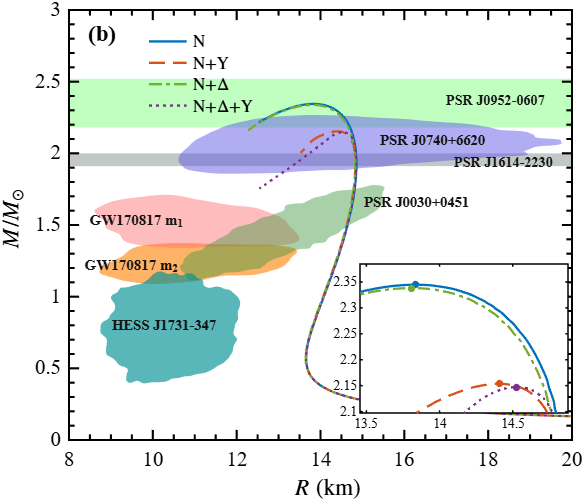}
		\label{fig:mr_with_sigma}
	\end{subfigure}
	
	\caption{\raggedright Mass--radius relations for neutron stars  with different particle compositions nucleonic matter ($N$), nucleonic matter with $\Delta$
		resonances ($N+\Delta$), nucleonic matter with hyperons ($N+Y$), and nucleonic matter with hyperons and $\Delta$ resonance ($N+Y+\Delta$).
		Results are shown (a) without and (b) with the
		scalar-cut potential.}
	\label{fig:sigma_cut_mr}
\end{figure}

Figure~\ref{fig:sigma_cut_mr} presents the mass--radius relations obtained for different particle compositions. In the absence of the scalar-cut, the maximum mass of the nucleonic configuration is $1.844\ M_\odot$ at $11.28$ km radius. In Fig.~\ref{fig:sigma_cut_mr} (a) the inclusion of hyperons and $\Delta$ resonances modifies the mass--radius curves, with the differences being more noticeable near the maximum-mass region. At lower masses, the curves approach one another, indicating that the effect of particle composition on the stellar radius is comparatively small in this part of the sequence. A noticeable change occurs when the scalar-cut potential is introduced, as shown in Fig.~\ref{fig:sigma_cut_mr} (b). The maximum mass increases to $2.345\,M_\odot$. The mass--radius curves for the different particle compositions also lie much closer to one another than in the calculation without the scalar-cut. The numeric values for each case is mentioned in Table \ref{tab:stellar_properties_sigma_comparison}. The particle composition also affects the supported mass. At anisotropic parameter, $\lambda_{\mathrm{BL}}=0$ including $\Delta$ resonances lowers the maximum mass to $1.762 M_\odot$, while the $N+Y$ and $N+\Delta+Y$ configurations reach approximately $1.572 M_\odot$ and $1.558 M_\odot$, respectively without scalar-cut potential. This ordering reflects the reduced pressure support supplied by the corresponding EoSs over the densities sampled by these configurations. Related effects of additional baryonic degrees of freedom have been discussed in studies of $\Delta$-admixed and hyperonic matter \cite{Drago:2014oja,Maslov:2015msa}. In particular, the inclusion of hyperons and $\Delta$ resonances produces indistinguishable differences in the maximum-mass region in this case due to the onset of $\Delta$ resonance as discussed previously. The comparison suggests that the scalar-cut has a substantial influence on the predicted properties of neutron stars in the present model. By modifying the behavior of the scalar mean field at high densities, it affects the pressure support provided by dense matter. The stiffness of mass--radius curve is justified from the Fig.~\ref{fig:eos}. The theoretical mass--radius predictions are further compared with observational constraints from the compact object in HESS J1731--347 \cite{Doroshenko:2022nwp}, the NICER measurements of PSR J0030+0451 \cite{Silva:2020acr} and PSR J0740+6620 \cite{Miller:2019cac}, and the gravitational-wave event GW170817 \cite{LIGOScientific:2018cki}. The corresponding observationally inferred mass--radius regions are represented by shaded contours in Fig.~\ref{fig:sigma_cut_mr}. In addition, the mass measurements of the massive pulsars PSR J0952--0607 ($2.35\pm0.17 M_\odot$) \cite{Romani:2022jhd}, and PSR J1614--2230 ($1.928\pm0.017 M_\odot$) \cite{Fonseca:2016tux}, are included as horizontal bands. These observational constraints provide important benchmarks for assessing the compatibility of the predicted stellar configurations with astrophysical measurements.

\begin{figure}[htbp]
	\centering
	
	\begin{subfigure}{0.48\textwidth}
		\centering
		\includegraphics[width=\textwidth]
		{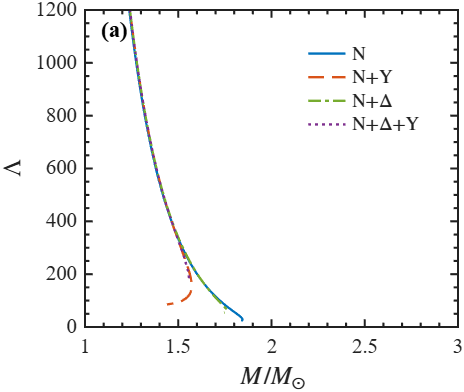}
		\label{fig:L_without_sigma}
	\end{subfigure}
	\hfill
	\begin{subfigure}{0.48\textwidth}
		\centering
		\includegraphics[width=\textwidth]
		{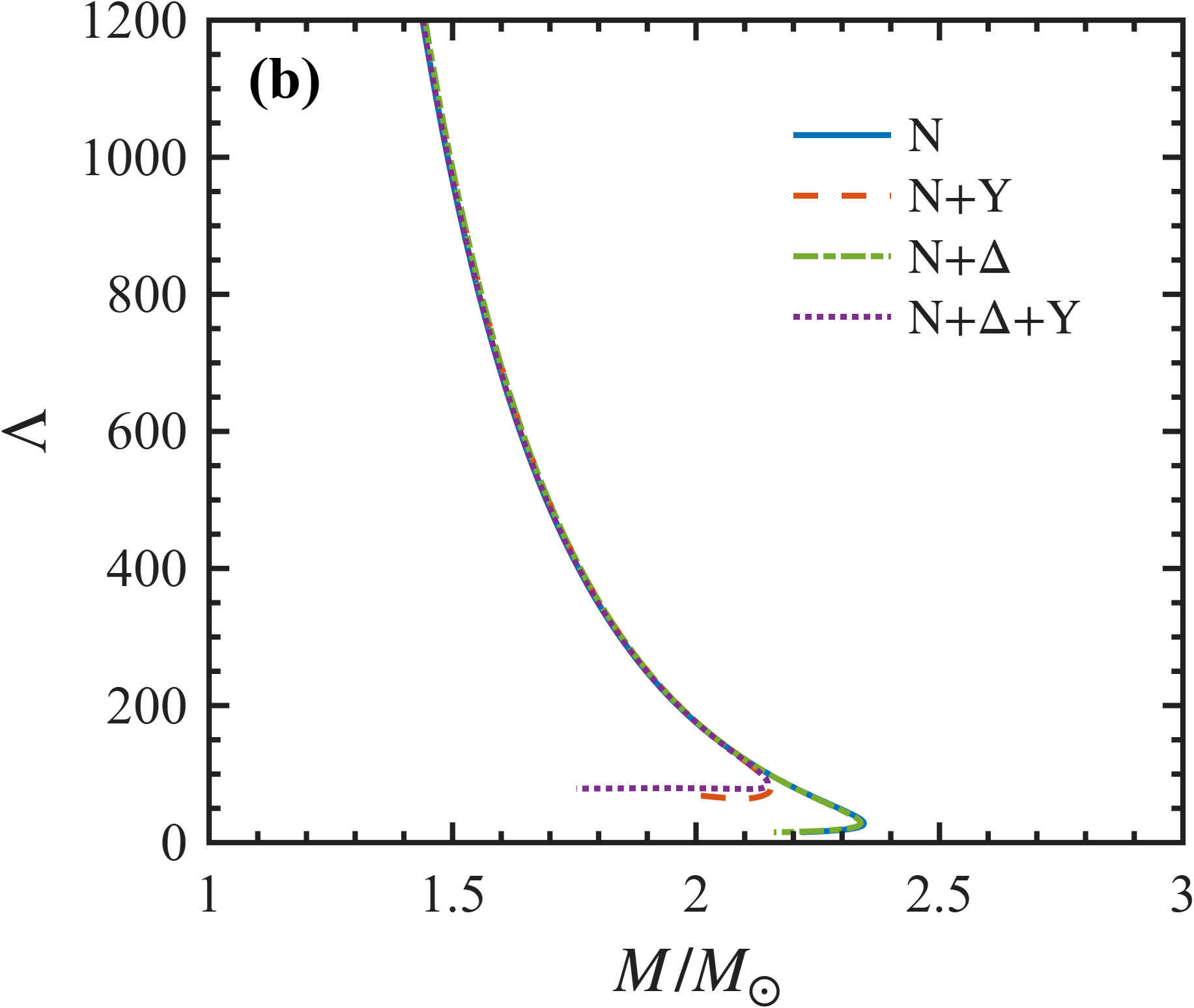}
		\label{fig:L_with_sigma}
	\end{subfigure}
	
	\caption{\raggedright Dimensionless tidal deformability
		($\Lambda$) as a function of neutron star mass
		($M/M_\odot$) for different particle compositions:
		nucleonic matter ($N$), nucleonic matter with $\Delta$
		resonances ($N+\Delta$), nucleonic matter with hyperons ($N+Y$), and nucleonic matter with hyperons and $\Delta$ resonance ($N+Y+\Delta$).
		The results are compared (a) without and
		(b) with the scalar-cut potential.}
	\label{fig:L}
\end{figure}

The variation of the dimensionless tidal deformability ($\Lambda$) is presented in Fig.~\ref{fig:L}  with neutron star mass for different particle compositions, considering both the cases with and without the scalar-cut potential. In both cases, the tidal deformability decreases rapidly with increasing stellar mass, indicating that more massive neutron stars are less susceptible to tidal deformation.
In the absence of the scalar-cut potential Fig.~\ref{fig:L} (a), the tidal deformability curves exhibit a similar mass dependence for all the compositions considered. The N and $N+\Delta$ configurations follow nearly identical trajectories over a substantial mass range, while the inclusion of hyperons introduces relatively small deviations, particularly toward the maximum-mass region. The termination of the stellar sequences at comparatively lower masses is consistent with the softening of the EoS associated with the emergence of additional baryonic degrees of freedom. Upon incorporating the scalar-cut potential Fig.~\ref{fig:L} (b), the characteristic decreasing behavior remains unchanged, whereas the stellar sequences extend to significantly higher gravitational masses. This extension can be attributed to the enhanced stiffness of the EoS at high densities, which allows the stellar configurations to support larger masses.

\begin{figure}[htbp]
	\centering
	
	\begin{subfigure}{0.48\textwidth}
		\centering
		\includegraphics[width=\textwidth]
		{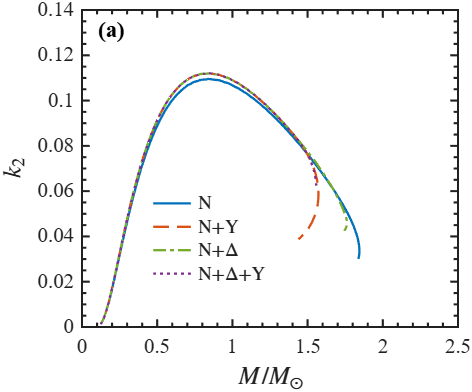}
		\label{fig:k2_without_sigma}
	\end{subfigure}
	\hfill
	\begin{subfigure}{0.48\textwidth}
		\centering
		\includegraphics[width=\textwidth]
		{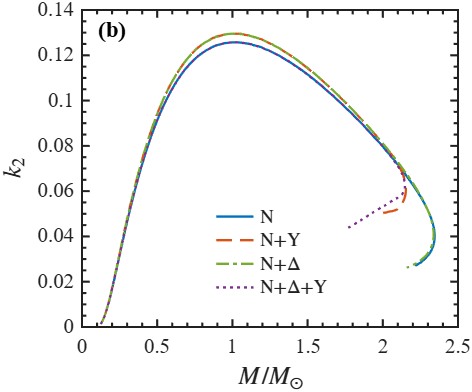}
		\label{fig:k2_with_sigma}
	\end{subfigure}
	
	\caption{\raggedright Tidal Love number ($k_2$)
		as a function of neutron star mass ($M/M_\odot$)
		for different particle compositions nucleonic matter ($N$), nucleonic matter with $\Delta$
		resonances ($N+\Delta$), nucleonic matter with hyperons ($N+Y$), and nucleonic matter with hyperons and $\Delta$ resonance ($N+Y+\Delta$).
		The results are shown (a) without and
		(b) with the scalar-cut potential.}
	\label{fig:k2}
\end{figure}

The variation of the tidal Love number ($k_2$) with neutron star mass for different particle compositions, with and without the scalar-cut potential, is shown in Fig.~\ref{fig:k2}. In both cases, $k_2$ initially increases with stellar mass, reaches a maximum, and then gradually decreases towards higher masses. Without the scalar-cut potential, the highest value of $k_2$ is approximately $0.11$, whereas the inclusion of the scalar-cut increases this value to around $0.13$. The peak also shifts slightly towards higher stellar masses. The composition which includes $N+H$, and $N+H+\Delta$ have the higher $k_2$ values in both the cases with and without scalar-cut potential and the composition $N$ reach the higher mass value as seen in Fig.~\ref{fig:sigma_cut_mr}. Previous investigations within relativistic mean-field and effective chiral models have examined the influence of hyperons and $\Delta$ resonances on the tidal properties of neutron stars, demonstrating the dependence of the tidal response on the baryonic composition and high-density behavior of the equation of state \cite{Kochankovski:2023trc, Jangal:2025maa, Rahmansyah:2020gar}. The tidal Love number characterizes the quadrupolar response of a neutron star to an external tidal field and is sensitive to its internal structure and compactness. Although the different particle compositions lead to similar values of $k_2$ over much of the common mass range, the inclusion of the scalar-cut changes both the maximum value and the mass dependence of the tidal response. These results complement the tidal deformability analysis and further illustrate the influence of the scalar-cut potential on neutron star properties.

\begin{figure}[htbp]
	\centering
	
	\begin{subfigure}{0.48\textwidth}
		\centering
		\includegraphics[width=\textwidth]
		{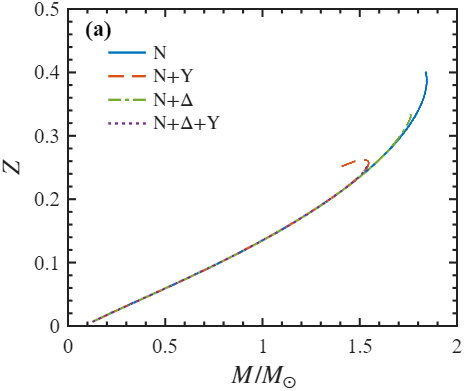}
		\label{fig:z_without_sigma}
	\end{subfigure}
	\hfill
	\begin{subfigure}{0.48\textwidth}
		\centering
		\includegraphics[width=\textwidth]
		{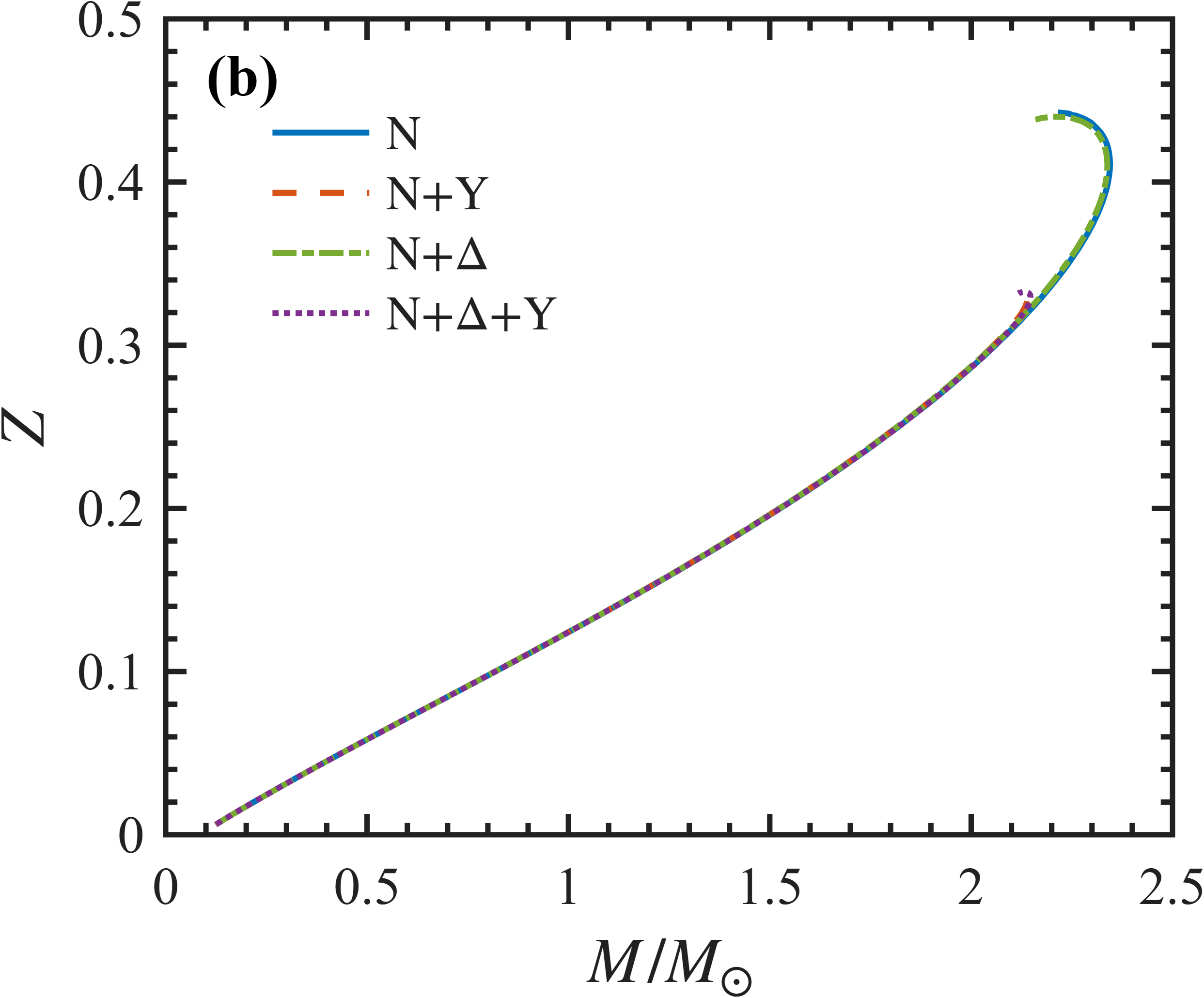}
		\label{fig:z_with_sigma}
	\end{subfigure}
	
	\caption{\raggedright Surface gravitational redshift ($Z$)
		as a function of neutron star mass ($M/M_\odot$)
		for different particle compositions nucleonic matter ($N$), nucleonic matter with $\Delta$
		resonances ($N+\Delta$), nucleonic matter with hyperons ($N+Y$), and nucleonic matter with hyperons and $\Delta$ resonance ($N+Y+\Delta$).
		The results are compared (a) without and
		(b) with the scalar-cut potential.}
	\label{fig:z}
\end{figure}

Figure~\ref{fig:z} shows the variation of the surface gravitational redshift ($Z$) with neutron star mass for different particle compositions, considering both the cases with and without the scalar-cut potential. In both cases, the gravitational redshift increases with stellar mass, indicating the increasing compactness of the stellar configurations. The curves corresponding to different particle compositions remain nearly identical over most of the mass range, suggesting that the inclusion of hyperons and $\Delta$ resonances produces only small differences in the surface redshift at a given stellar mass. Without the scalar-cut potential, the redshift increases gradually and reaches a maximum value of $0.40$ near the maximum-mass configuration. When the scalar-cut potential is included, the redshift extends to higher stellar masses and reaches a slightly larger maximum value of $0.44$. This behavior is consistent with the corresponding mass--radius relations, where the scalar-cut allows the stellar configurations to support higher maximum masses.

\subsection{Impact of Pressure Anisotropy on Neutron Star Properties}

\begin{figure}[htbp]
	\centering
	
	\begin{subfigure}{0.48\textwidth}
		\centering
		\includegraphics[width=\textwidth]
		{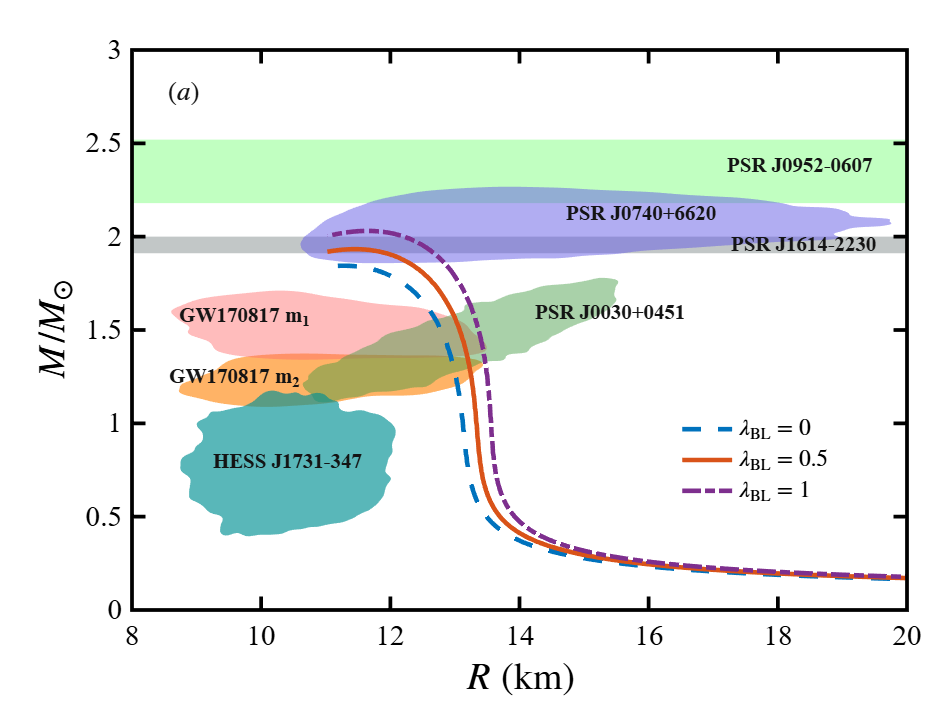}
	\end{subfigure}
	\hfill
	\begin{subfigure}{0.48\textwidth}
		\centering
		\includegraphics[width=\textwidth]
		{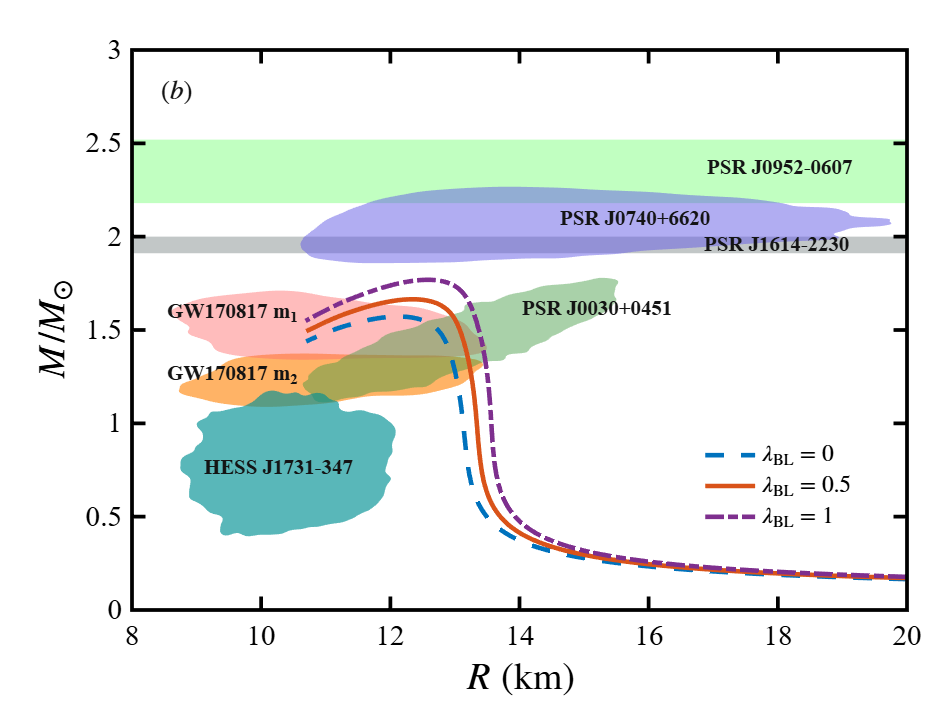}
	\end{subfigure}
	
	\begin{subfigure}{0.48\textwidth}
		\centering
		\includegraphics[width=\textwidth]
		{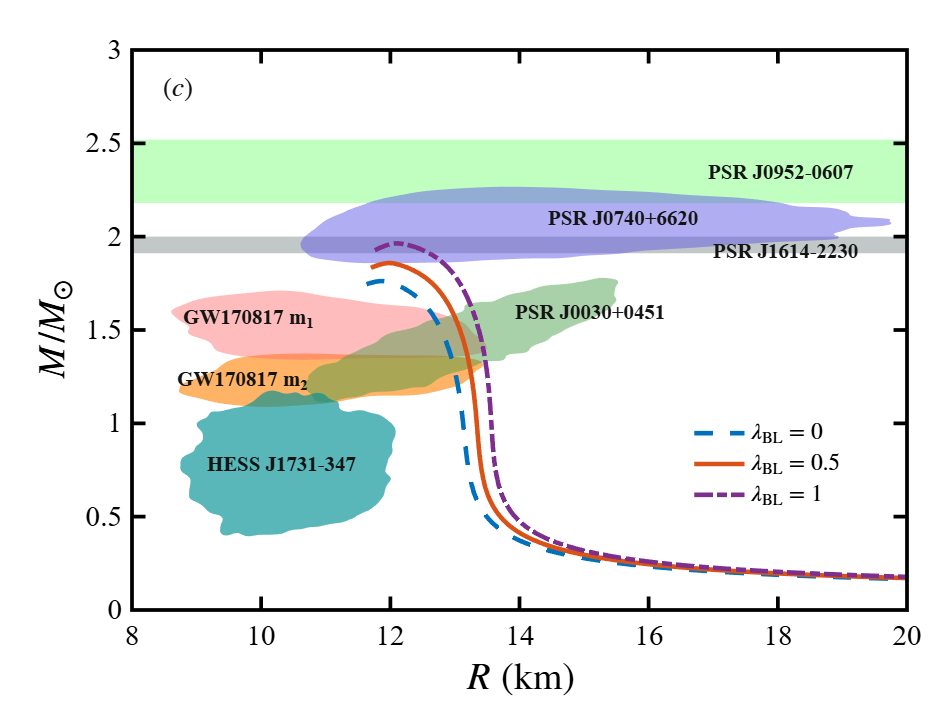}
	\end{subfigure}
	\hfill
	\begin{subfigure}{0.48\textwidth}
		\centering
		\includegraphics[width=\textwidth]
		{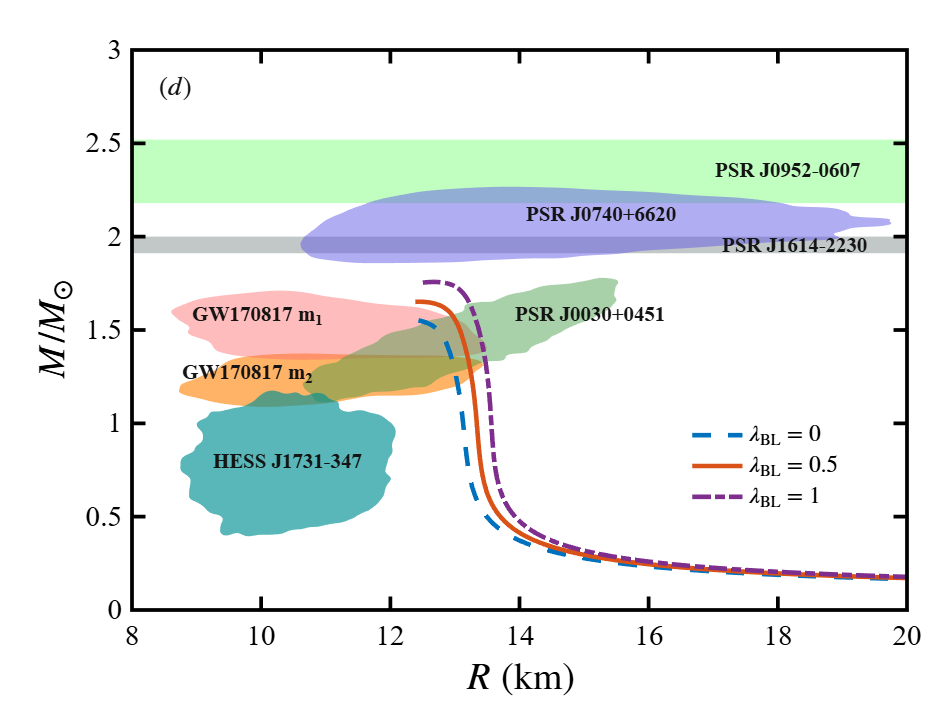}
	\end{subfigure}
	\caption{\raggedright Mass--radius relations of anisotropic neutron stars for different particle compositions in the absence of the scalar-cut potential: (a) nucleonic matter ($N$), (b) nucleonic matter with hyperons ($N+Y$), (c) nucleonic matter with $\Delta$ resonances ($N+\Delta$), and (d) nucleonic matter containing both hyperons and $\Delta$ resonances ($N+Y+\Delta$). The curves correspond to the Bowers--Liang anisotropy parameters $\lambda_{\mathrm{BL}}=0$, $0.5$ and $1$.}
	\label{fig:m_anisotropy_without_sigma}
	
\end{figure}

\begin{figure}[htbp]
	\centering
	
	\begin{subfigure}{0.48\textwidth}
		\centering
		\includegraphics[width=\textwidth]
		{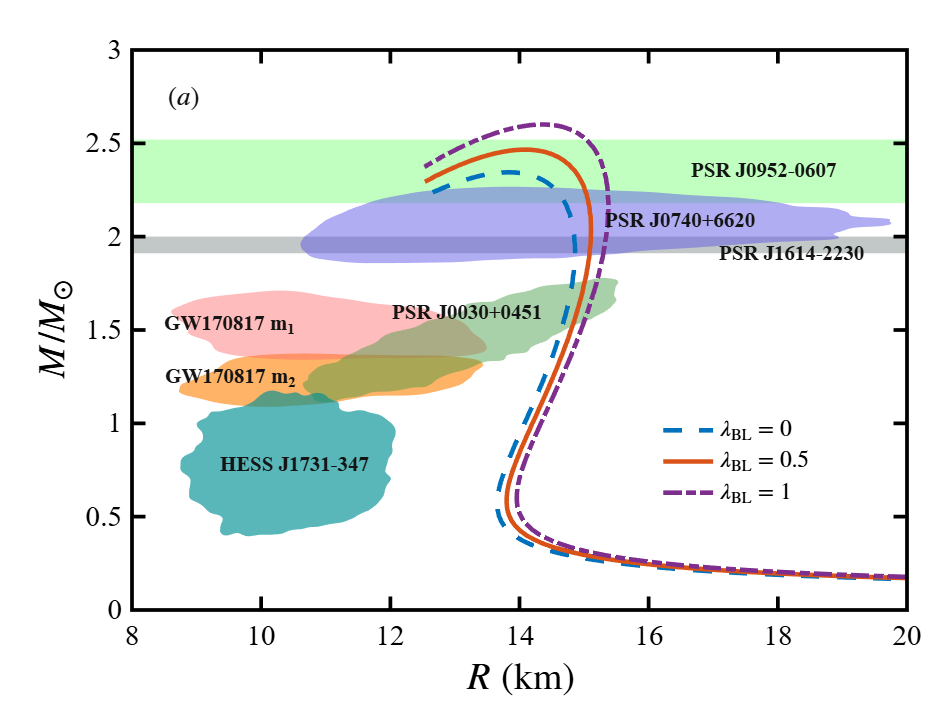}
	\end{subfigure}
	\hfill
	\begin{subfigure}{0.48\textwidth}
		\centering
		\includegraphics[width=\textwidth]
		{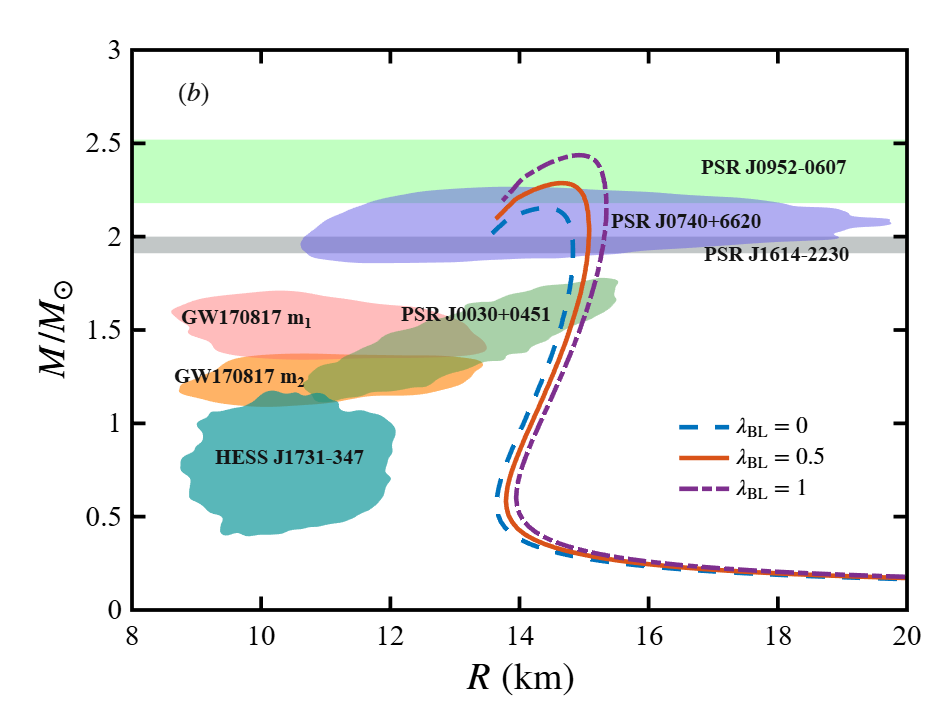}
	\end{subfigure}
	
	\begin{subfigure}{0.48\textwidth}
		\centering
		\includegraphics[width=\textwidth]
		{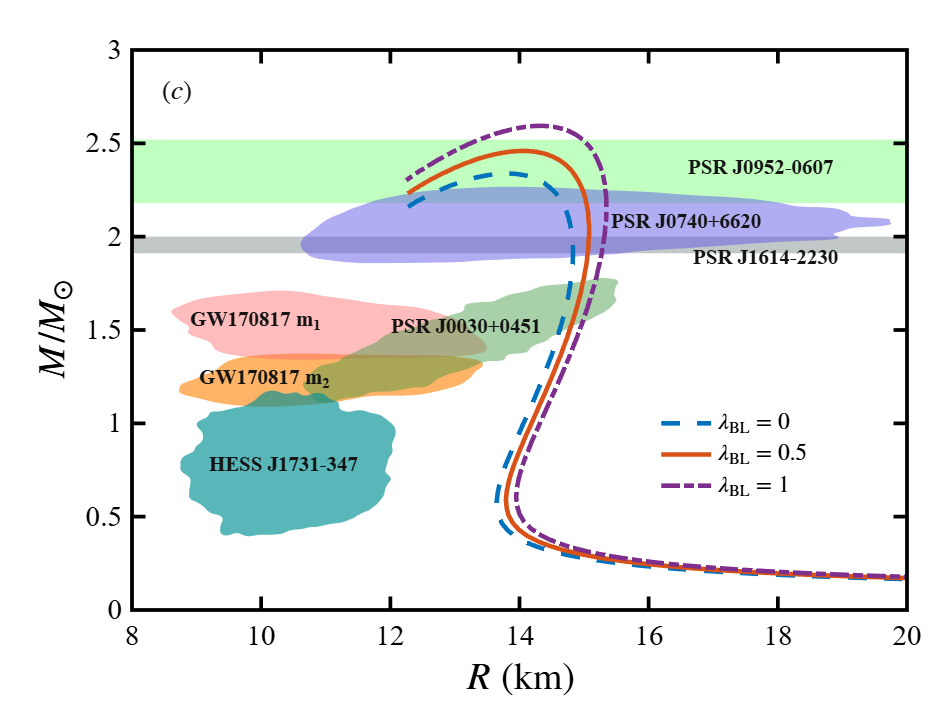}
	\end{subfigure}
	\hfill
	\begin{subfigure}{0.48\textwidth}
		\centering
		\includegraphics[width=\textwidth]
		{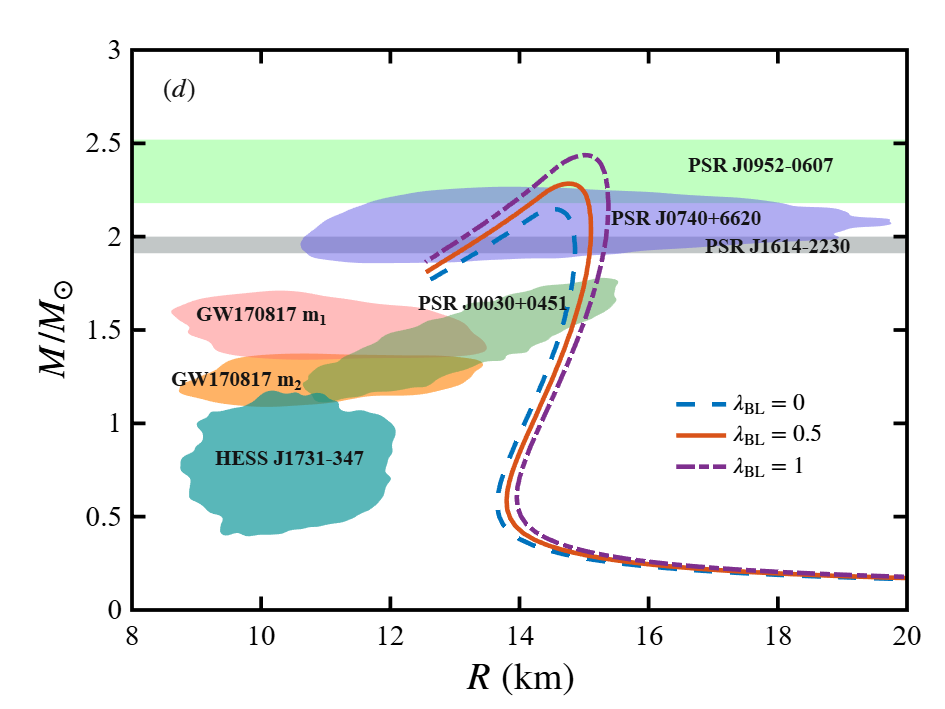}
	\end{subfigure}
	\caption{\raggedright Mass--radius relations of anisotropic neutron stars for different particle compositions in the presence of the scalar-cut potential (a) nucleonic matter ($N$), (b) nucleonic matter with hyperons ($N+Y$), (c) nucleonic matter with $\Delta$ resonances ($N+\Delta$), and (d) nucleonic matter containing both hyperons and $\Delta$ resonances ($N+Y+\Delta$). The curves correspond to the Bowers--Liang anisotropy parameters $\lambda_{\mathrm{BL}}=0$, $0.5$, and $1$.}
	\label{fig:m_anisotropy_sigma}
	
\end{figure}

Having established the properties of neutron stars under isotropic
conditions, we now extend our investigation to include the effects
of pressure anisotropy, characterized by the difference between
the tangential and radial pressure components. The pressure
anisotropy is incorporated through the Bowers--Liang prescription
by varying the anisotropy parameter $\lambda_{\mathrm{BL}}$,
with $\lambda_{\mathrm{BL}}=0$ corresponding to the isotropic limit.
We systematically investigate the interplay between pressure
anisotropy and different baryonic compositions and its implications
for the structural and tidal properties of neutron stars. The mass–radius relations for the four particle compositions without the scalar-cut potential, considering $\lambda_{\mathrm{BL}}=0$, $0.5$, and $1$ are presented in Fig.~\ref{fig:m_anisotropy_without_sigma}. For all the particle compositions considered, an increase in $\lambda_{\mathrm{BL}}$ leads to an increase in the maximum gravitational mass. This behavior can be understood from the modified hydrostatic equilibrium equation, in which the anisotropic contribution $2(P_t-P_r)/r$ becomes positive for $\lambda_{\mathrm{BL}}>0$. The resulting outward force partially counterbalances gravitational attraction, allowing the stellar configurations to sustain larger masses. The isotropic limit is recovered at $\lambda_{\mathrm{BL}}=0$. This response is consistent with earlier investigations of anisotropic stellar configurations \cite{Bowers:1974tgi,Rahmansyah:2020gar,Rahmansyah:2021gzt}. In the present formalism, pressure anisotropy is introduced at the macroscopic level through the hydrostatic equilibrium equation, without modifying the microscopic EoS. For nucleonic matter, shown in Fig.~\ref{fig:m_anisotropy_without_sigma}(a), the increase in maximum mass can be seen and the values are presented in Table \ref{tab:stellar_properties_sigma_comparison} in which differences are visible in with scalar-cut and without scalar-cut potential. The anisotropy partly compensates for the reduction caused by the additional degrees of freedom in supported mass, although the increase depends on the composition. At anisotropic parameter $\lambda_{\mathrm{BL}}=0.5$, the maximum masses are $1.858 M_\odot$ for $N+\Delta$, $1.663 M_\odot$ for $N+Y$, and $1.654 M_\odot$ for $N+\Delta+Y$ while for $\lambda_{\mathrm{BL}}=1$ the maximum masses are $1.964 M_\odot$ for $N+\Delta$, $1.769 M_\odot$ for $N+Y$, and $1.757 M_\odot$ for $N+\Delta+Y$. The Fig.~\ref{fig:m_anisotropy_sigma} shows the corresponding results with the scalar-cut potential at $f_{s,core}=0.4$. By restricting the high-density evolution of the scalar fields, the cut increases the stiffness of the EoS. This mechanism provides a way to raise neutron star maximum masses while preserving the nuclear-matter description near saturation \cite{Maslov:2015lma,Maslov:2015msa,Patra:2022lds,Ma:2022knr}. For nucleonic matter, the maximum masses become approximately $2.345$, $2.466$ and $2.601 M_\odot$ for $\lambda_{\mathrm{BL}}=0$, $0.5$ and $1$, respectively. Compared with Fig.~\ref{fig:m_anisotropy_without_sigma}, both the maximum mass and its corresponding radius increase appreciably. The scalar-cut and pressure anisotropy therefore influence stellar structure through distinct mechanisms, the former changes the microscopic EoS, while the latter changes the balance of forces within the star.
The hyperonic configurations also support substantially larger masses when the scalar-cut is included. For $N+Y$ matter, the isotropic maximum mass is approximately $2.154 M_\odot$, increasing to $2.286 M_\odot$ and $2.436 M_\odot$ for $\lambda_{\mathrm{BL}}=0.5$ and $1$ respectively. The $N+\Delta+Y$ configurations give similar trend. Comparing Figs.~\ref{fig:m_anisotropy_without_sigma} and \ref{fig:m_anisotropy_sigma} also reveals that the differences between compositions with and without $\Delta$ resonance become much smaller after introducing the scalar-cut. For example, the isotropic maximum masses of $N$ and $N+\Delta$ matter are approximately $2.345 M_\odot$ and $2.338 M_\odot$, respectively. Their close agreement is consistent with the delayed appearance of $\Delta$ resonances discussed in the particle-population analysis. Small differences remain between the saved sequences, including a slightly higher maximum mass for $N+\Delta+Y$ than for $N+Y$. The small differences in the maximum masses indicate that the influence of $\Delta$ resonances remains marginal in the presence of the scalar-cut potential for the considered values of $\lambda_{\mathrm{BL}}$. The shaded observational regions provide complementary benchmarks for these predictions. The mass measurements of PSR J1614–2230 and PSR J0952–0607 constrain the mass scale that a viable model must support \cite{Fonseca:2016tux,Romani:2022jhd}, while the mass–radius inference for PSR J0740+6620 and the GW170817 analysis also constrain stellar radii \cite{Miller:2021qha,LIGOScientific:2018cki}.

\begin{figure}[htbp]
	\centering
	
	\begin{subfigure}{0.48\textwidth}
		\centering
		\includegraphics[width=\textwidth]
		{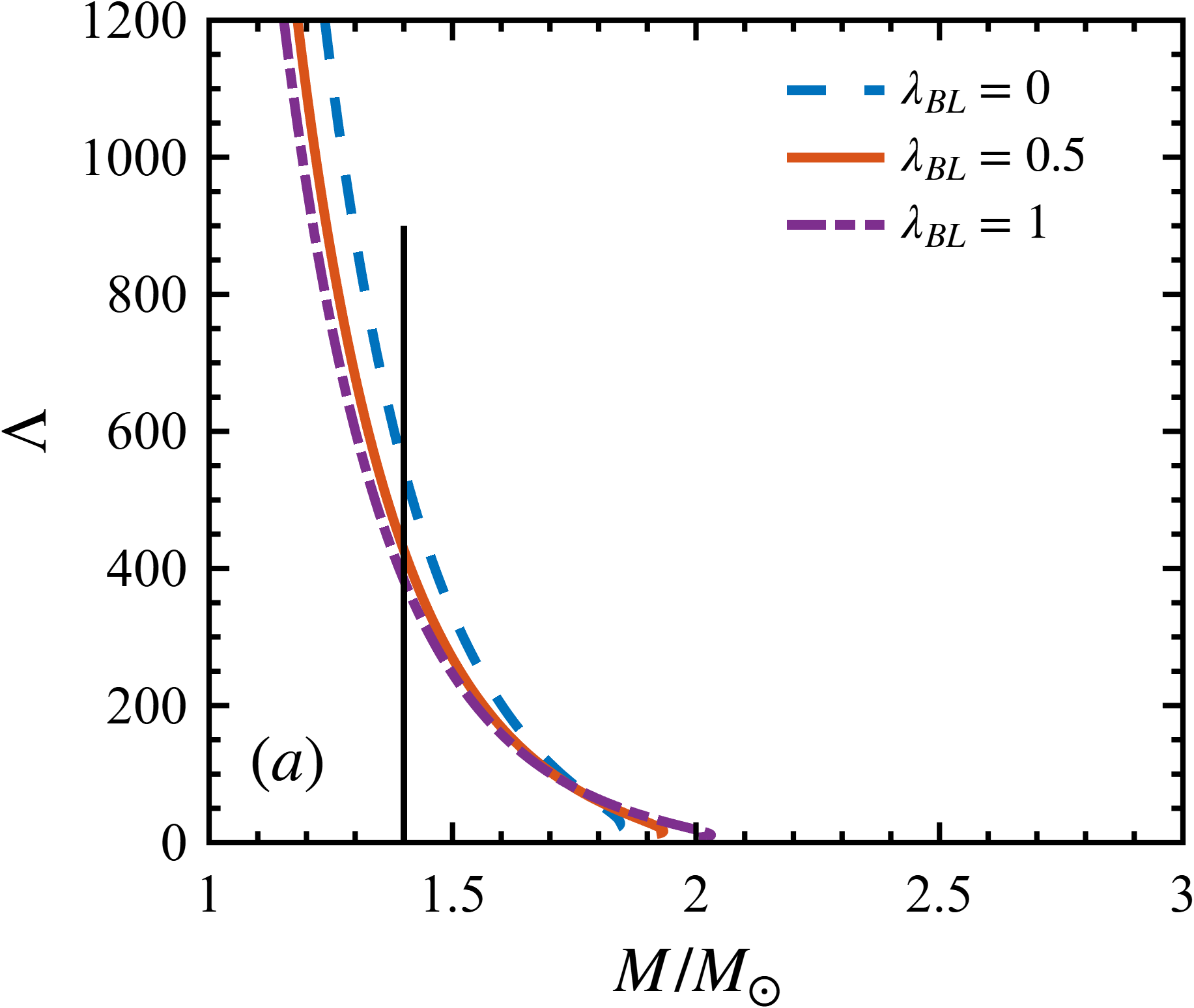}
		\label{fig:l_without_sigma_anisotropy}
	\end{subfigure}
	\hfill
	\begin{subfigure}{0.48\textwidth}
		\centering
		\includegraphics[width=\textwidth]
		{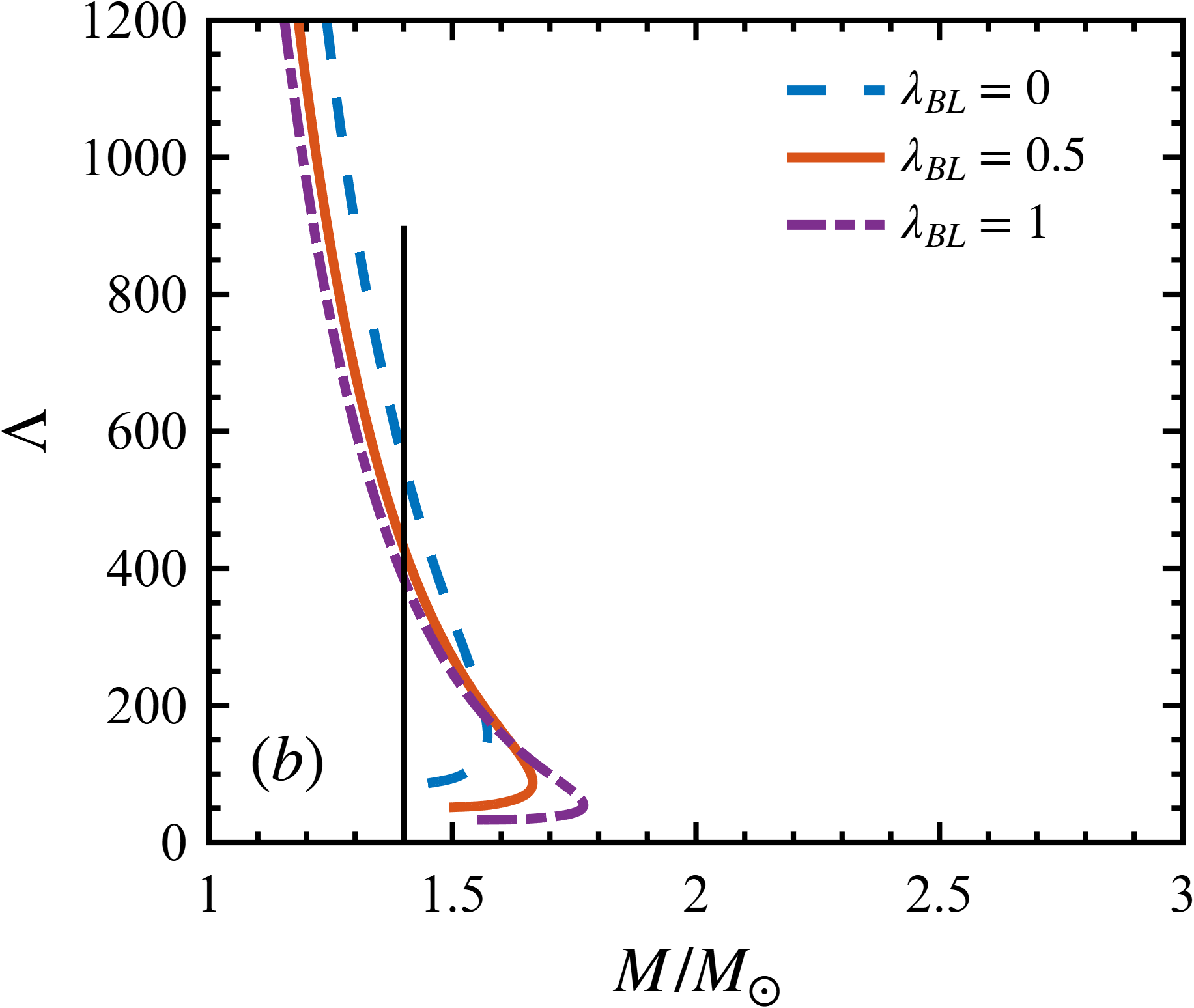}
		\label{fig:l_h_without_sigma_anisotropy_h}
	\end{subfigure}
	\begin{subfigure}{0.48\textwidth}
		\centering
		\includegraphics[width=\textwidth]
		{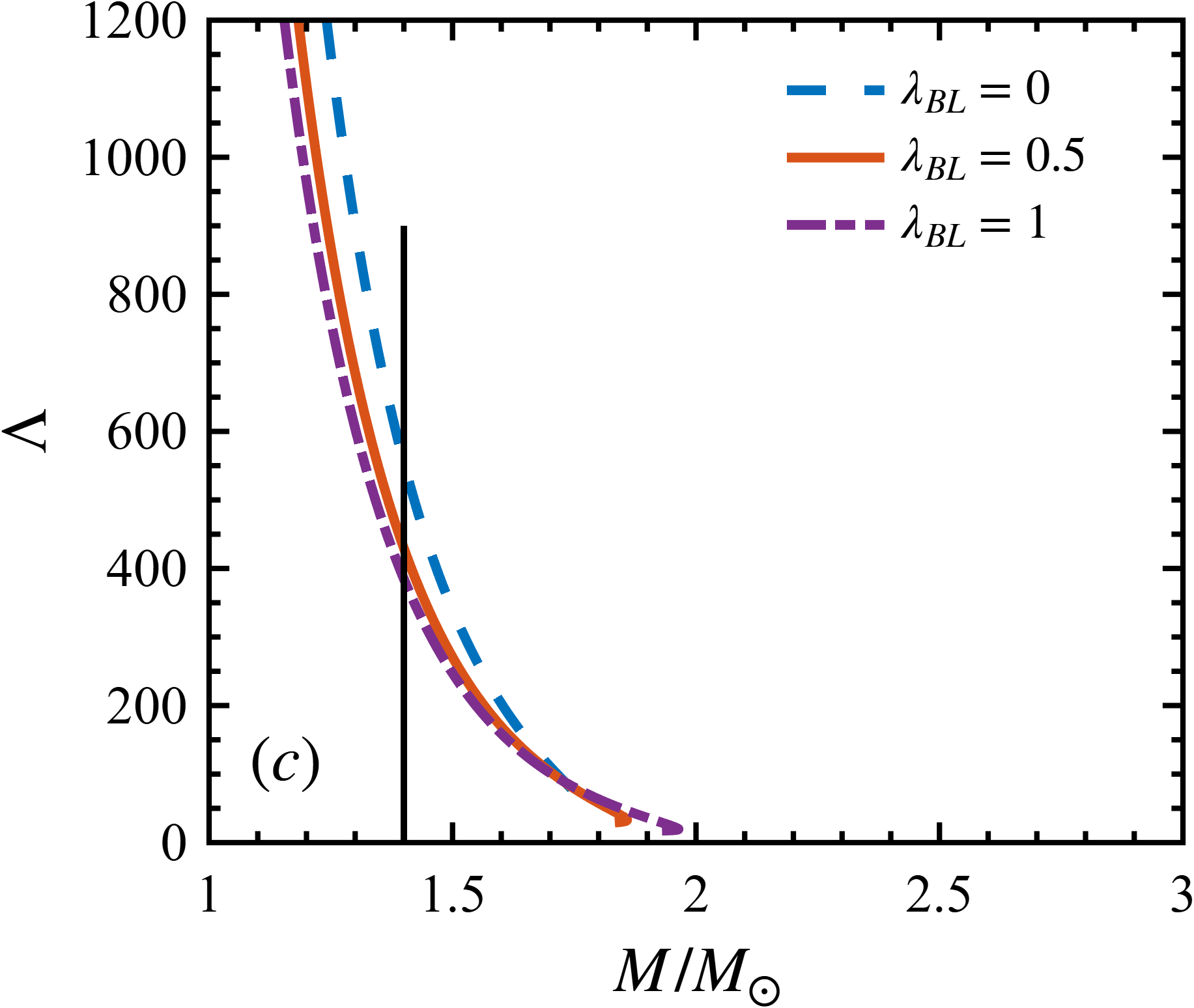}
		\label{fig:l_d_without_sigma_anisotropy_d}
	\end{subfigure}
	\hfill
	\begin{subfigure}{0.48\textwidth}
		\centering
		\includegraphics[width=\textwidth]
		{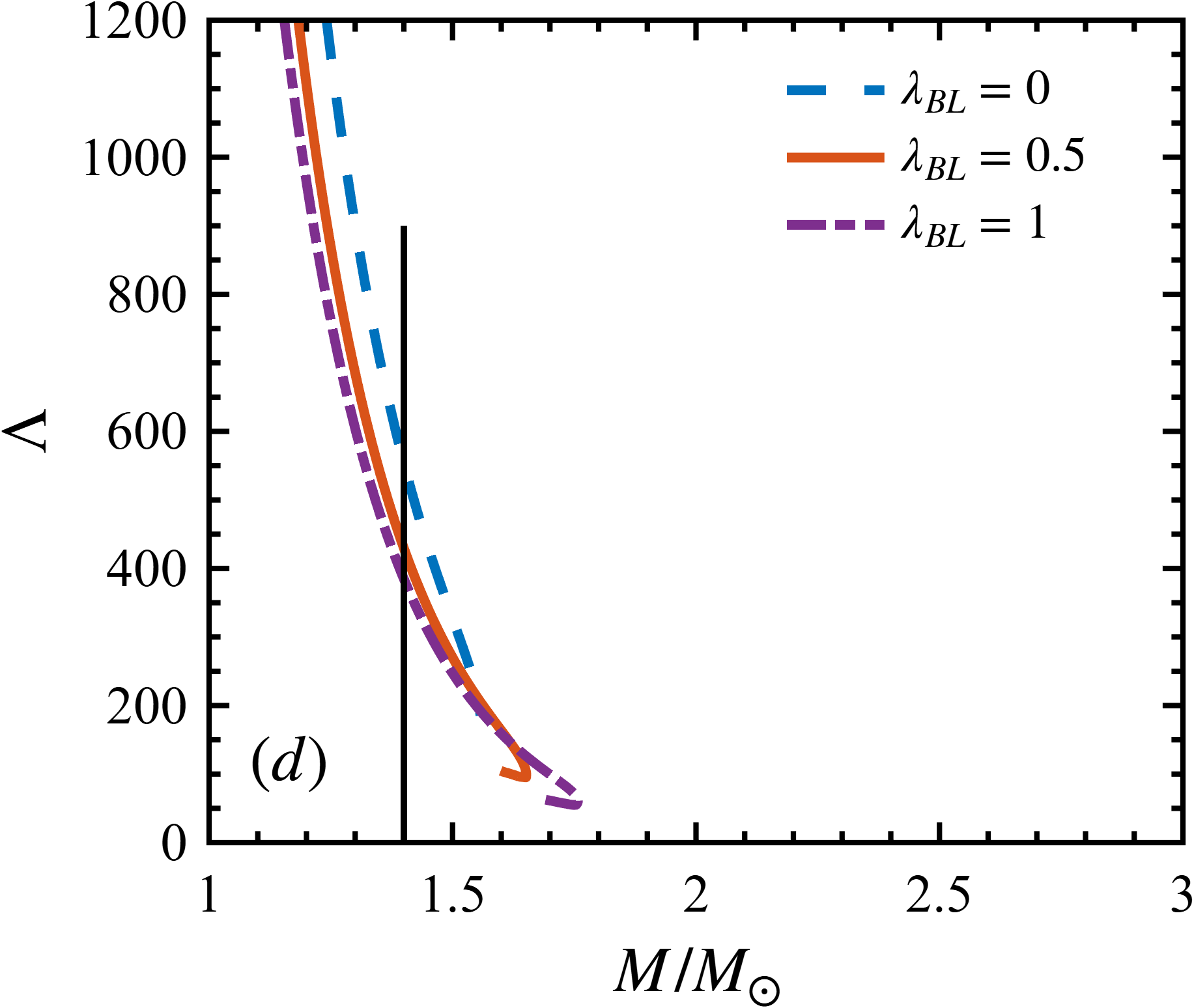}
		\label{fig:l_nhd_without_sigma_anisotropy_hd}
	\end{subfigure}
	\caption{\raggedright Dimensionless tidal deformability ($\Lambda$)	as a function of neutron star mass, considering BL anisotropy parameters $\lambda_{\mathrm{BL}}=0,0.5,$ and $1$. Panels in the absence of scalar-cut potential  (a) nucleonic matter ($N$), (b) nucleonic matter with hyperons ($N+Y$), (c) nucleonic matter with $\Delta$ resonances ($N+\Delta$), and (d) nucleonic matter containing both hyperons and $\Delta$ resonances ($N+Y+\Delta$).}
	\label{fig:l_anisotropy}
	
\end{figure}

\begin{figure}[htbp]
	\centering
	
	\begin{subfigure}{0.48\textwidth}
		\centering
		\includegraphics[width=\textwidth]
		{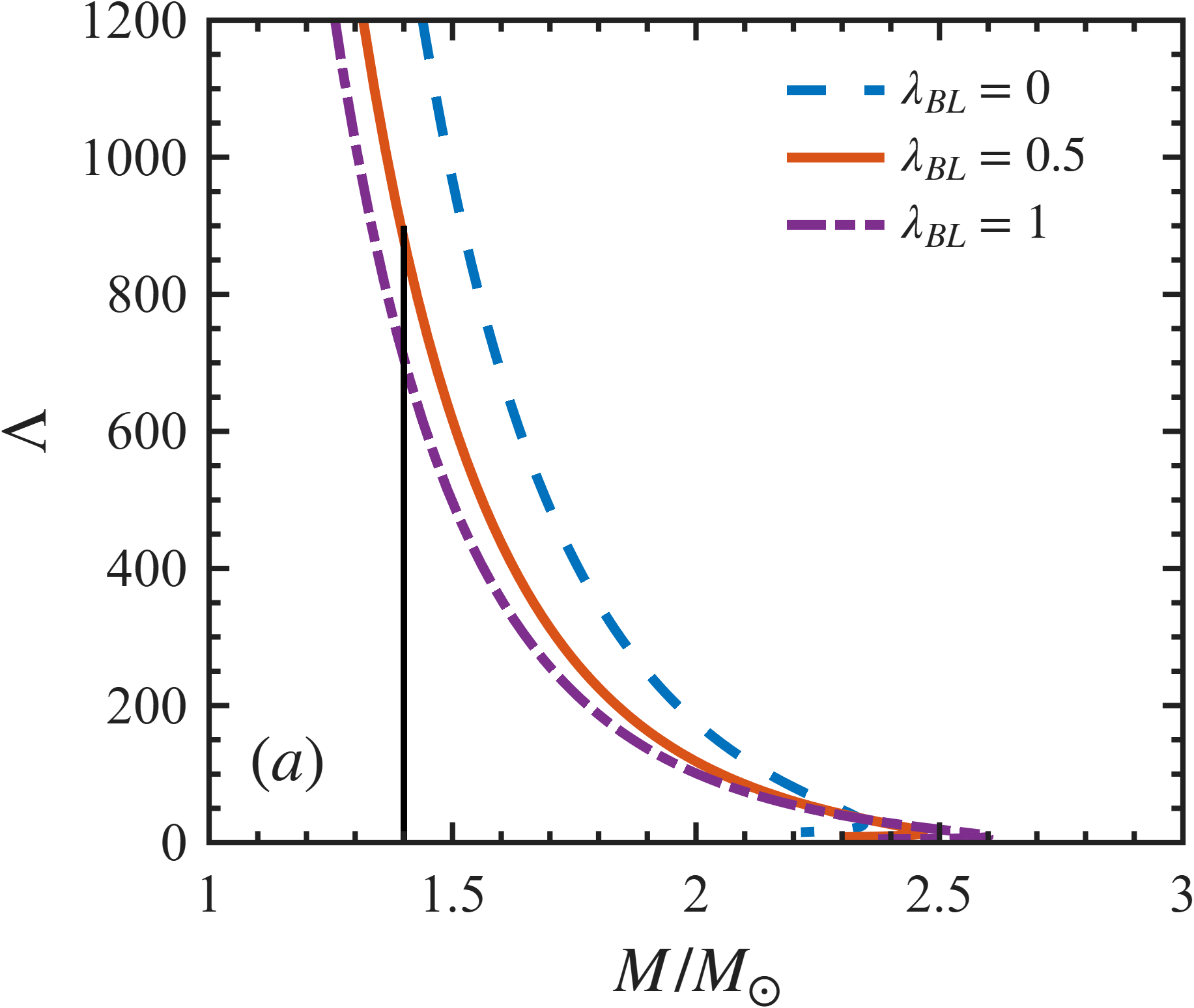}
		\label{fig:l_with_sigma_anisotropy}
	\end{subfigure}
	\hfill
	\begin{subfigure}{0.48\textwidth}
		\centering
		\includegraphics[width=\textwidth]
		{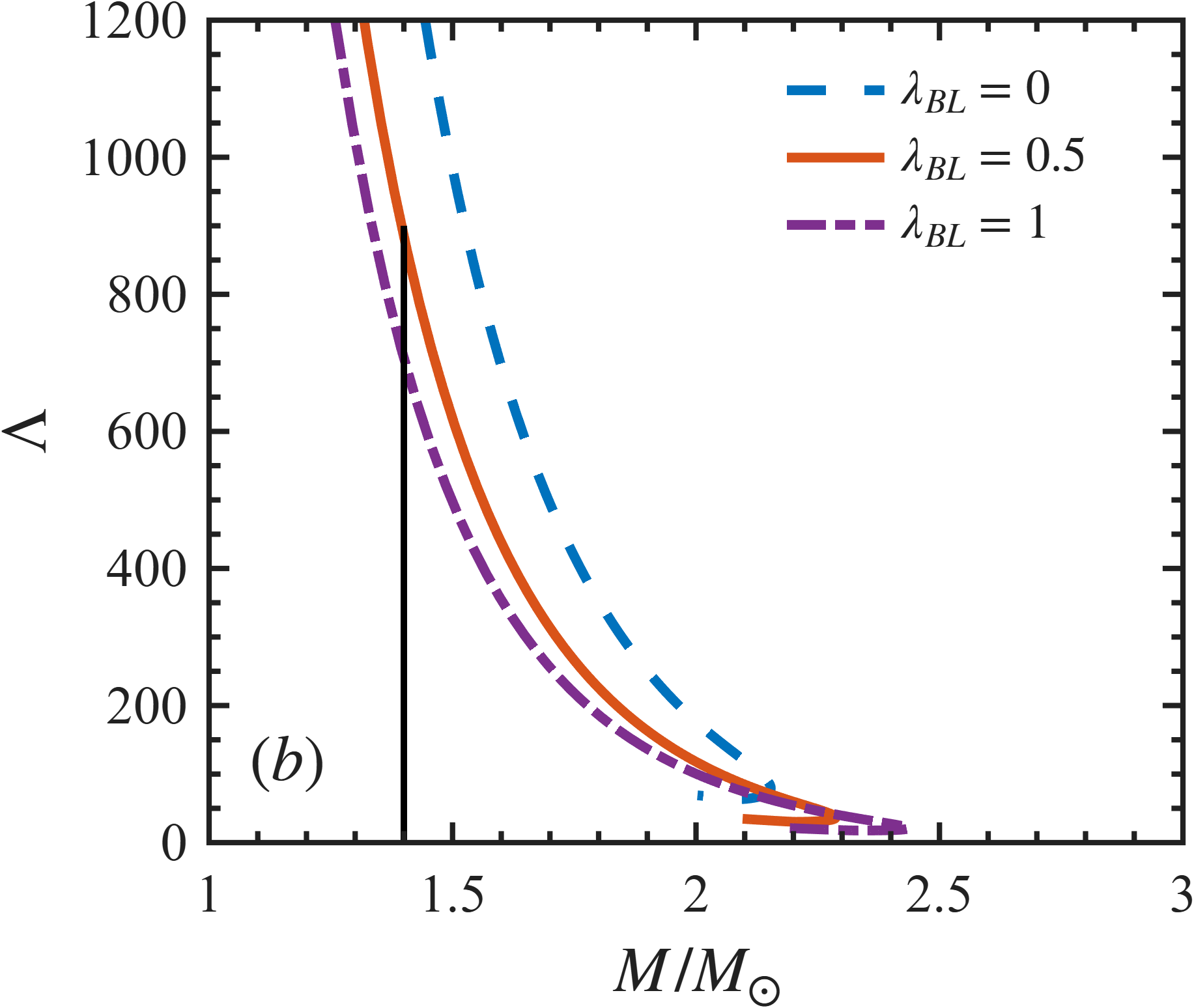}
		\label{fig:l_h_with_sigma_anisotropy_h}
	\end{subfigure}
	
	\begin{subfigure}{0.48\textwidth}
		\centering
		\includegraphics[width=\textwidth]
		{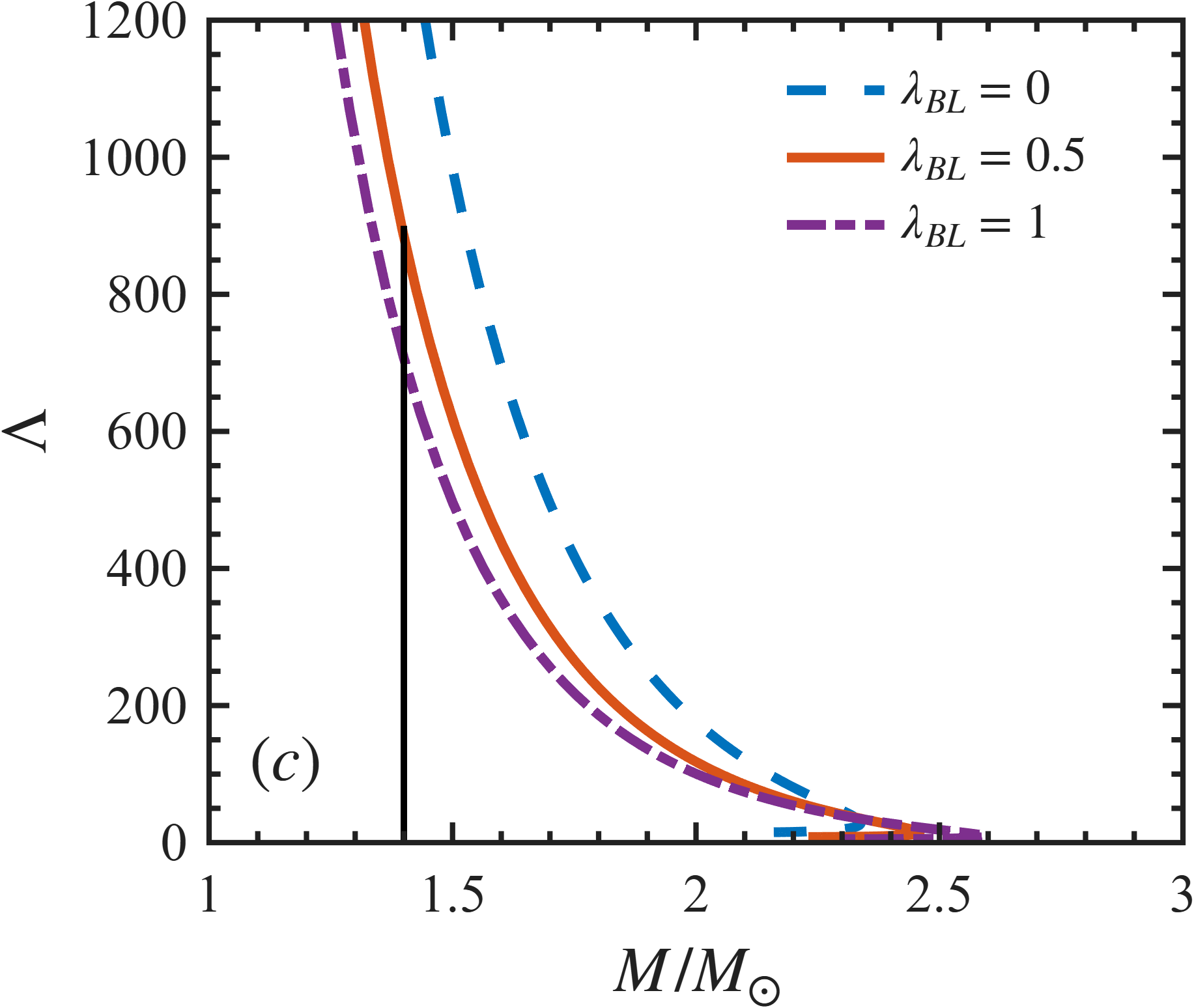}
		\label{fig:l_d_with_sigma_anisotropy_d}
	\end{subfigure}
	\hfill
	\begin{subfigure}{0.48\textwidth}
		\centering
		\includegraphics[width=\textwidth]
		{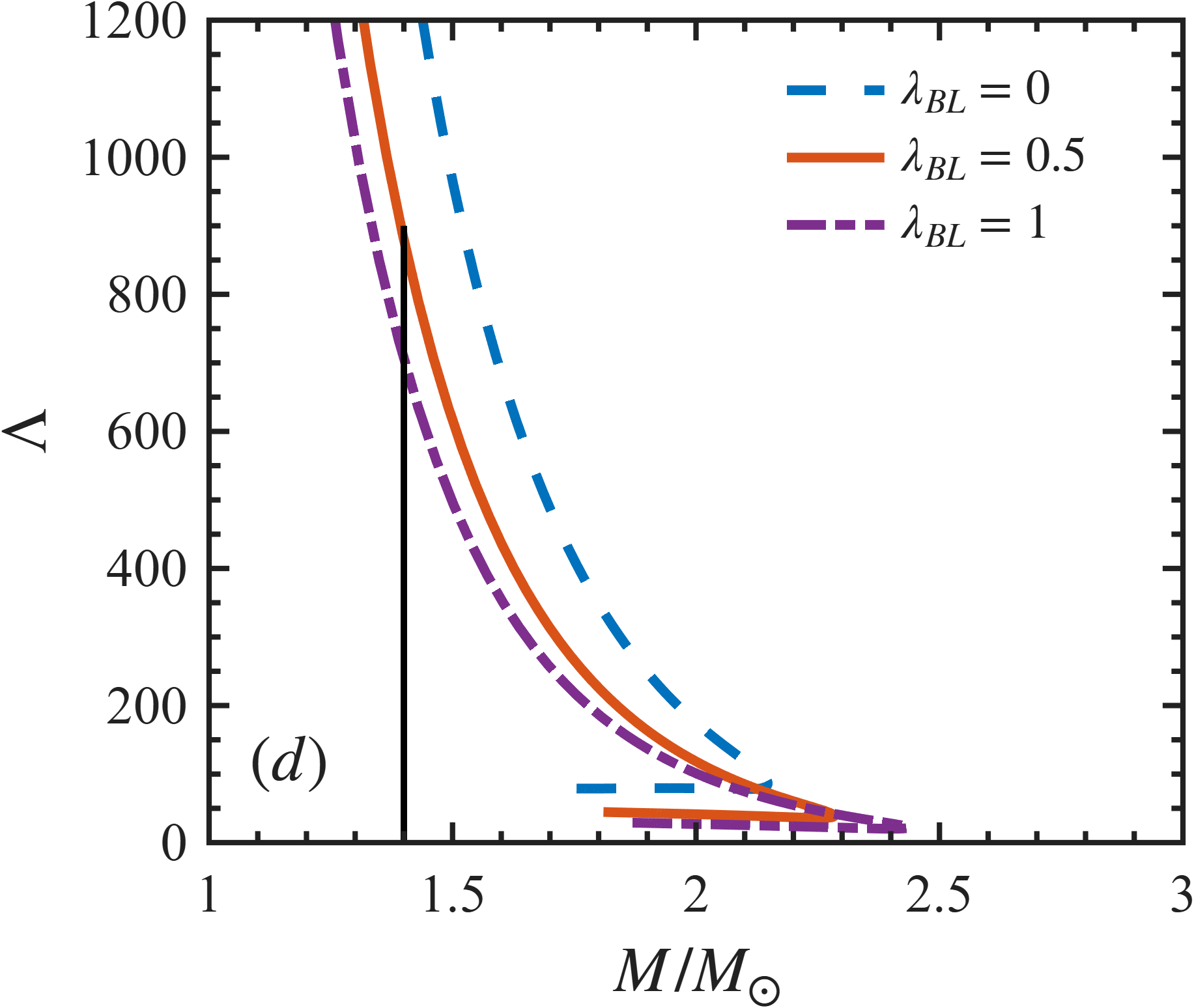}
		\label{fig:l_nhd_with_sigma_anisotropy_hd}
	\end{subfigure}
	\caption{\raggedright Dimensionless tidal deformability ($\Lambda$)	as a function of neutron star mass, considering BL anisotropy parameters  $\lambda_{\mathrm{BL}}=0,0.5,$ and $1$.	Panels in the presence of scalar-cut potential  (a) nucleonic matter ($N$), (b) nucleonic matter with hyperons ($N+Y$), (c) nucleonic matter with $\Delta$ resonances ($N+\Delta$), and (d) nucleonic matter containing both hyperons and $\Delta$ resonances ($N+Y+\Delta$).}
	\label{fig:l_d_anisotropy}
	
\end{figure}

Figures~\ref{fig:l_anisotropy} and \ref{fig:l_d_anisotropy} present the dimensionless tidal deformability for the four particle compositions without and with the inclusion of scalar-cut potential, respectively. Along the portions of the sequences preceding the mass maximum, $\Lambda$ generally decreases with increasing stellar mass. This behavior follows from its dependence on both the quadrupolar Love number and stellar compactness, $\Lambda=(2/3)k_2C^{-5}$, where $C=GM/R$ \cite{Lopes:2024wfk}. 
The trend of $\Lambda$ with increasing mass in our sequences is	consistent with earlier calculations for hyperonic neutron stars and with recent results obtained using semi-microscopic equations of state	\cite{Kochankovski:2023trc}. Pressure anisotropy changes both the equilibrium structure and the calculated tidal response. Studies of anisotropic stars have likewise demonstrated that tidal properties depend on the adopted anisotropy prescription, which must be considered when connecting theoretical predictions with observations \cite{Rahmansyah:2020gar,Yagi:2015hda,Rahmansyah:2022drp}. Without the scalar-cut potential, increasing $\lambda_{\mathrm{BL}}$ from $0$ to $1$ reduces $\Lambda_{1.4}$ from $545.37$ to $383.25$ for nucleonic matter. Across the four compositions, $\Lambda_{1.4}$ lies between $544$ and $555$ in the isotropic case and between $383$ and $385$ at $\lambda_{\mathrm{BL}}=1$ (Table~\ref{tab:stellar_properties_sigma_comparison}). A qualitatively similar dependence of $\Lambda_{1.4}$ on
$\lambda_{\mathrm{BL}}$ was reported by Lopes and Das for anisotropic hybrid stars employing the Bowers--Liang prescription, with $\Lambda_{1.4}$ decreasing from $523$ to $349$ over the same range of anisotropy parameters \cite{Lopes:2024wfk}. With the scalar-cut potential, the sequences extend to higher masses and have larger $\Lambda_{1.4}$ at the same value of $\lambda_{\mathrm{BL}}$. For nucleonic matter, $\Lambda_{1.4}$ decreases with the increase in $\lambda_{\mathrm{BL}}$. Over the same change, $k_{2,1.4}$ decreases from $0.1162$ to $0.0540$, the decrease in the Love number outweighs the increase in $C^{-5}$ associated with the radius at fixed mass. The extension to higher maximum masses is consistent with the high-density stiffening reported for nucleonic and hyperon-rich matter in Ref.~\cite{Iqbal:2025pis}. The enhanced pressure support produces larger stellar radii and modifies the internal density distribution, both of which affect the tidal response. The extension towards larger masses is consistent with the stiffening mechanism associated with restricted scalar-field evolution \cite{Maslov:2015lma,Maslov:2015msa}.

\begin{figure}[htbp]
	\centering
	
	\begin{subfigure}{0.48\textwidth}
		\centering
		\includegraphics[width=\textwidth]
		{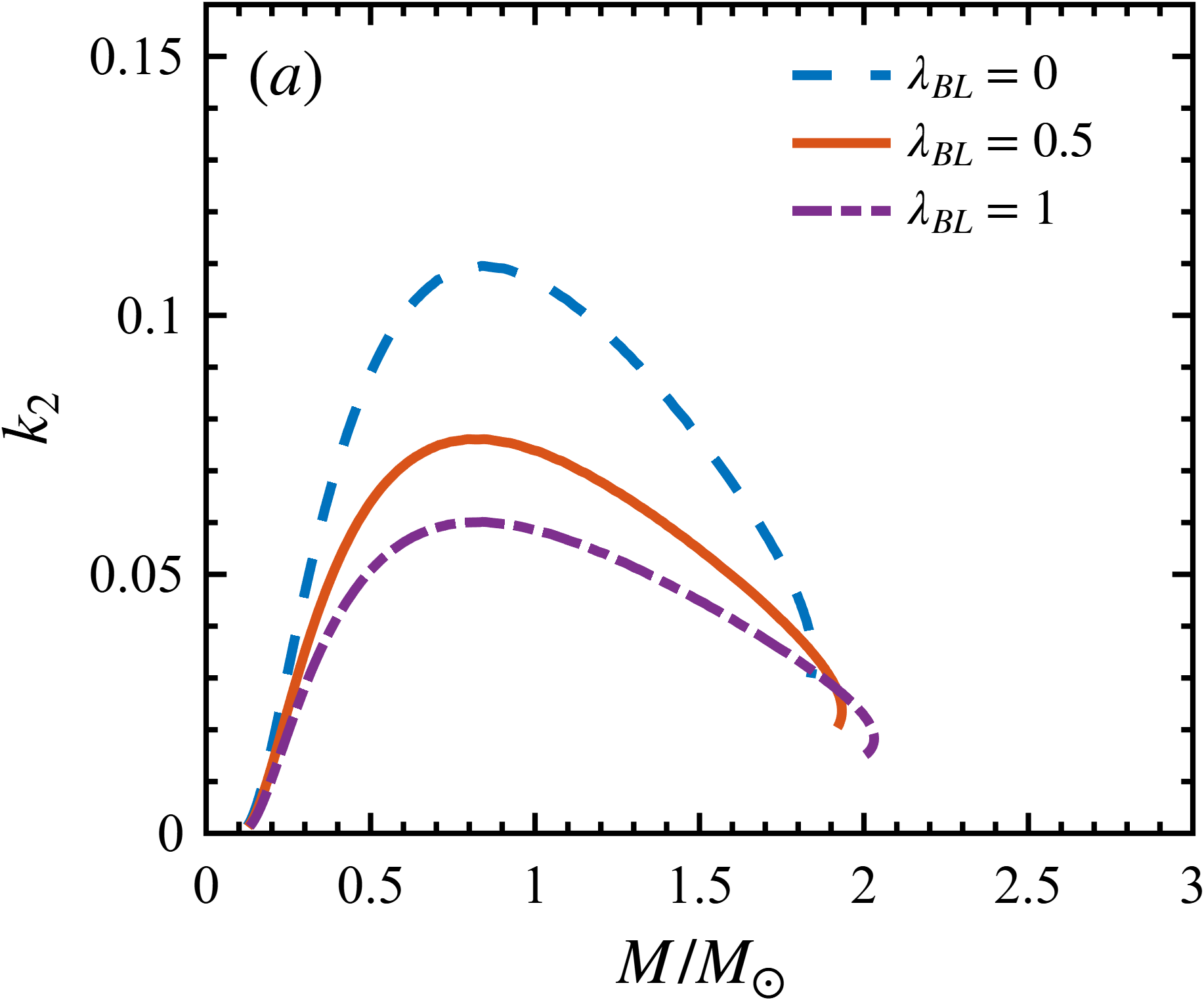}
		%		\caption{Without the scalar-cut.}
		\label{fig:k2_without_sigma_anisotropy}
	\end{subfigure}
	\hfill
	\begin{subfigure}{0.48\textwidth}
		\centering
		\includegraphics[width=\textwidth]
		{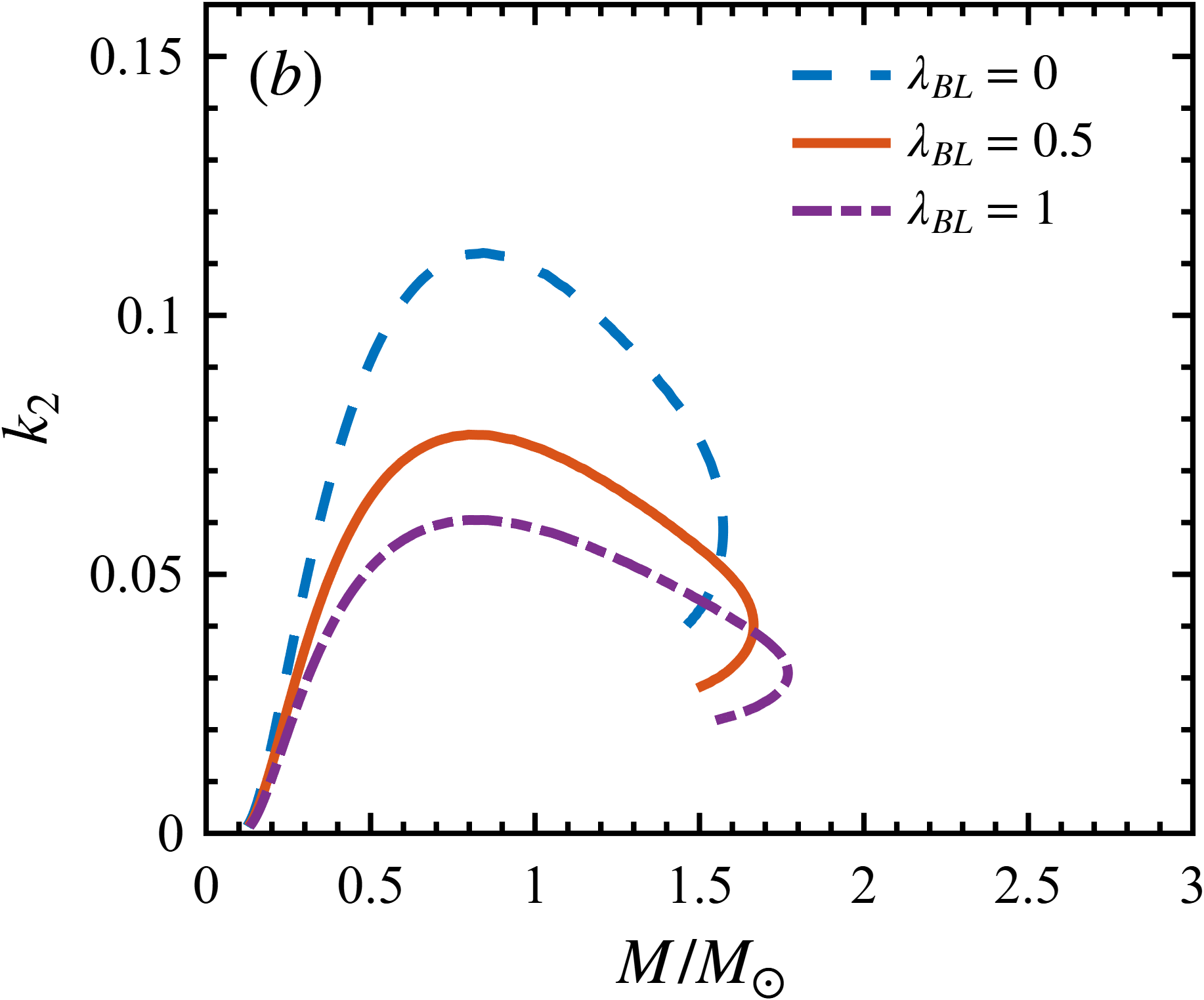}
		%		\caption{Without the scalar-cut.}
		\label{fig:k2_h_without_sigma_anisotropy_h}
	\end{subfigure}
	\begin{subfigure}{0.48\textwidth}
		\centering
		\includegraphics[width=\textwidth]
		{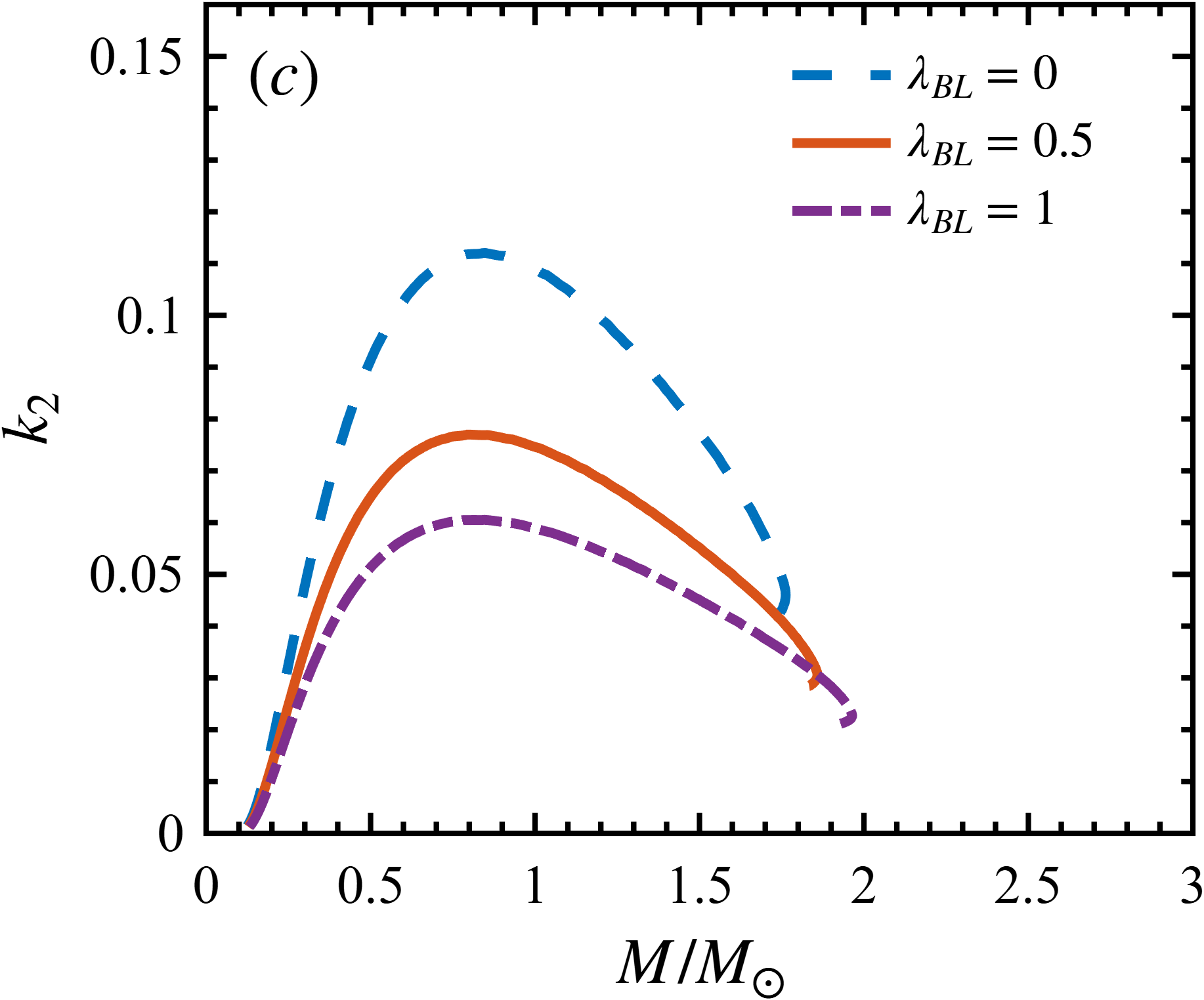}
		%		\caption{With the scalar-cut
			%			($f_s^{\mathrm{core}}=0.4$).}
		\label{fig:k2_with_sigma_anisotropy}
	\end{subfigure}
	\hfill
	\begin{subfigure}{0.48\textwidth}
		\centering
		\includegraphics[width=\textwidth]
		{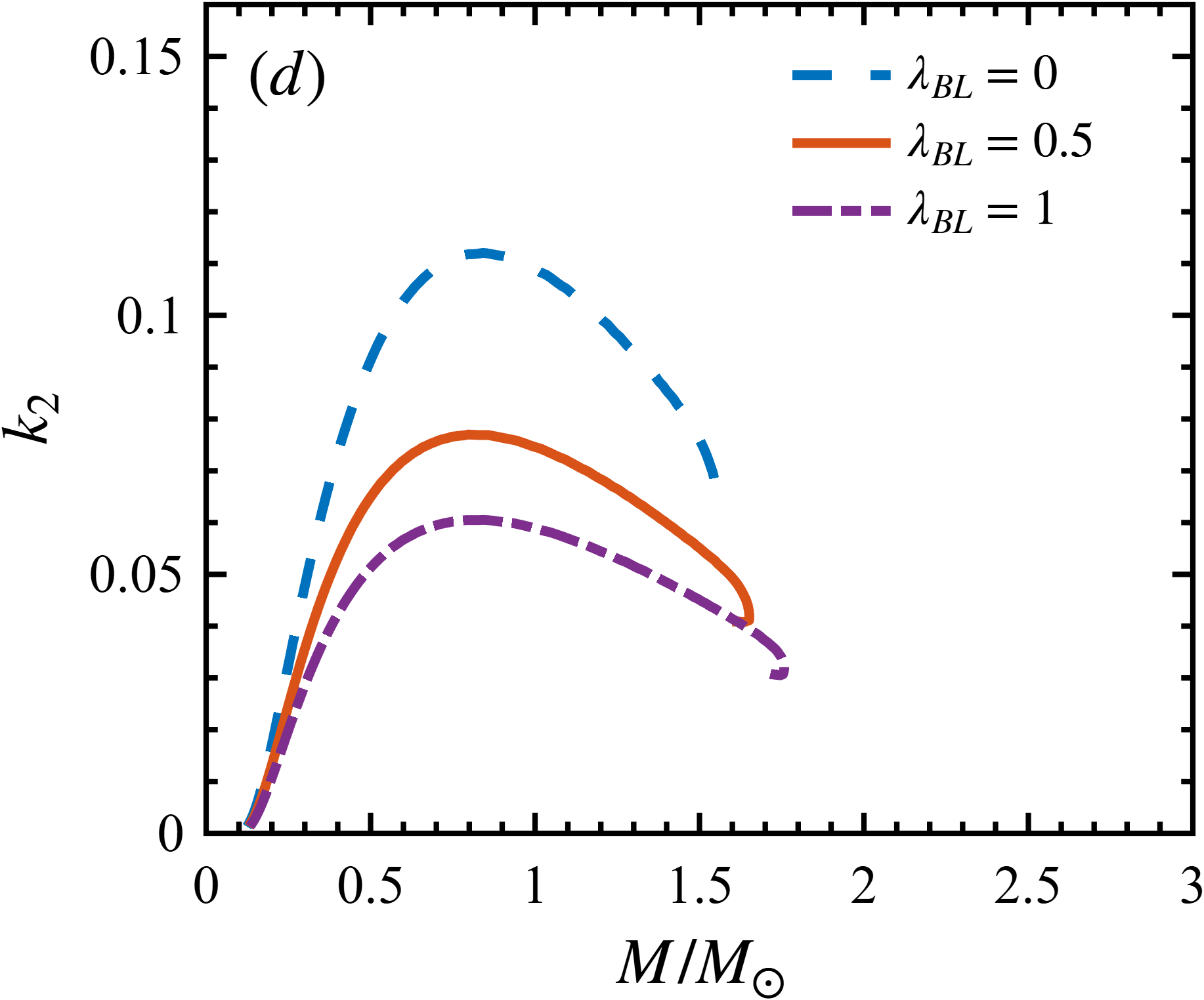}
		%		\caption{Without the scalar-cut.}
		\label{fig:k2_nhd_without_sigma_anisotropy_hd}
	\end{subfigure}

	\caption{\raggedright Tidal Love number ($k_2$)
		as a function of neutron star mass ($M/M_\odot$), considering BL anisotropy parameters
		$\lambda_{\mathrm{BL}}=0,0.5,$ and $1$.
		Panels in the absence of scalar-cut potential  (a) nucleonic matter ($N$), (b) nucleonic matter with hyperons ($N+Y$), (c) nucleonic matter with $\Delta$ resonances ($N+\Delta$), and (d) nucleonic matter containing both hyperons and $\Delta$ resonances ($N+Y+\Delta$).}
	\label{fig:k2_anisotropy}
\end{figure}

\begin{figure}[htbp]
	\centering
	
	\begin{subfigure}{0.48\textwidth}
		\centering
		\includegraphics[width=\textwidth]
		{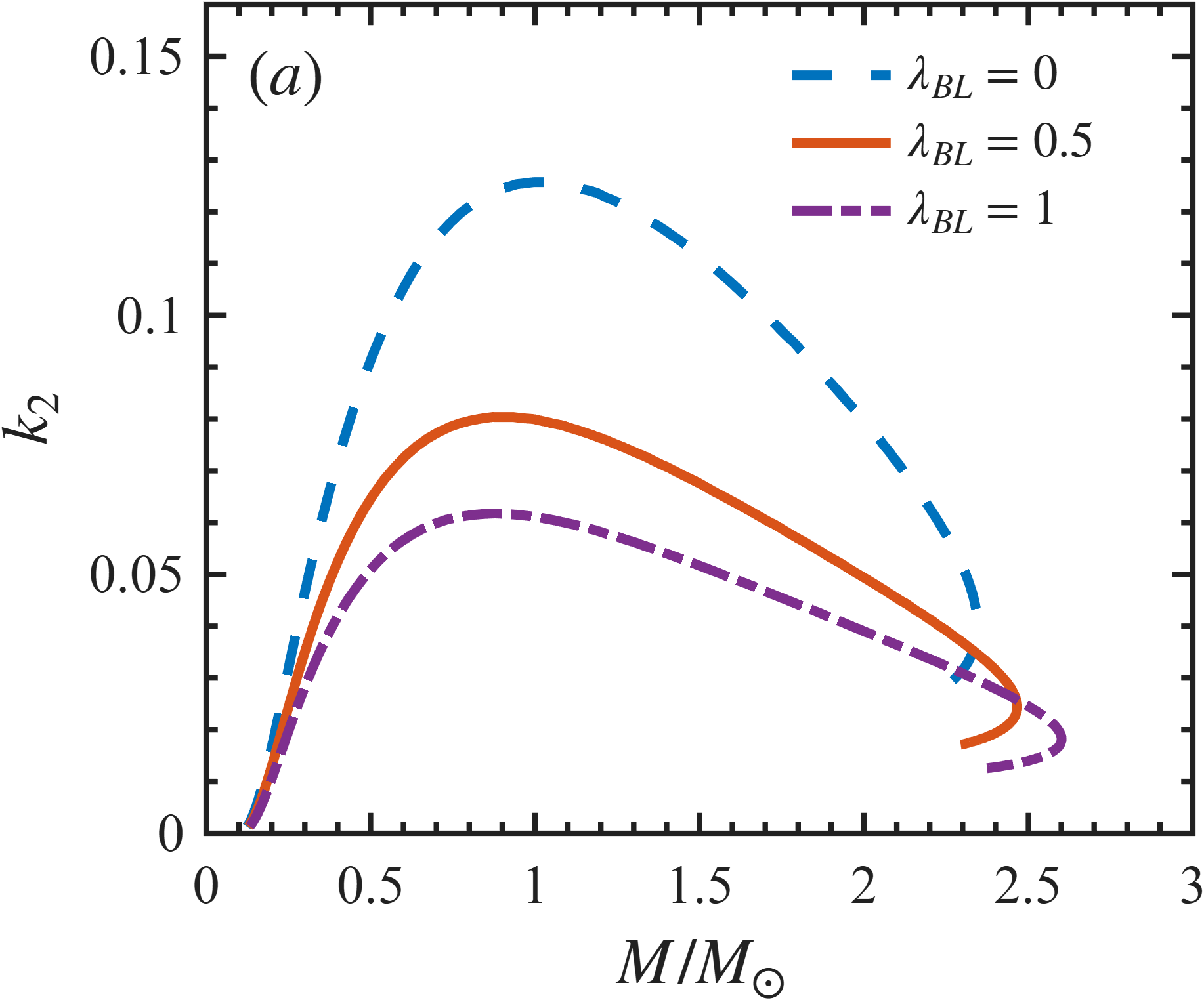}
		\label{fig:k2_without_sigma_anisotropy_d}
	\end{subfigure}
	\hfill
	\begin{subfigure}{0.48\textwidth}
		\centering
		\includegraphics[width=\textwidth]
		{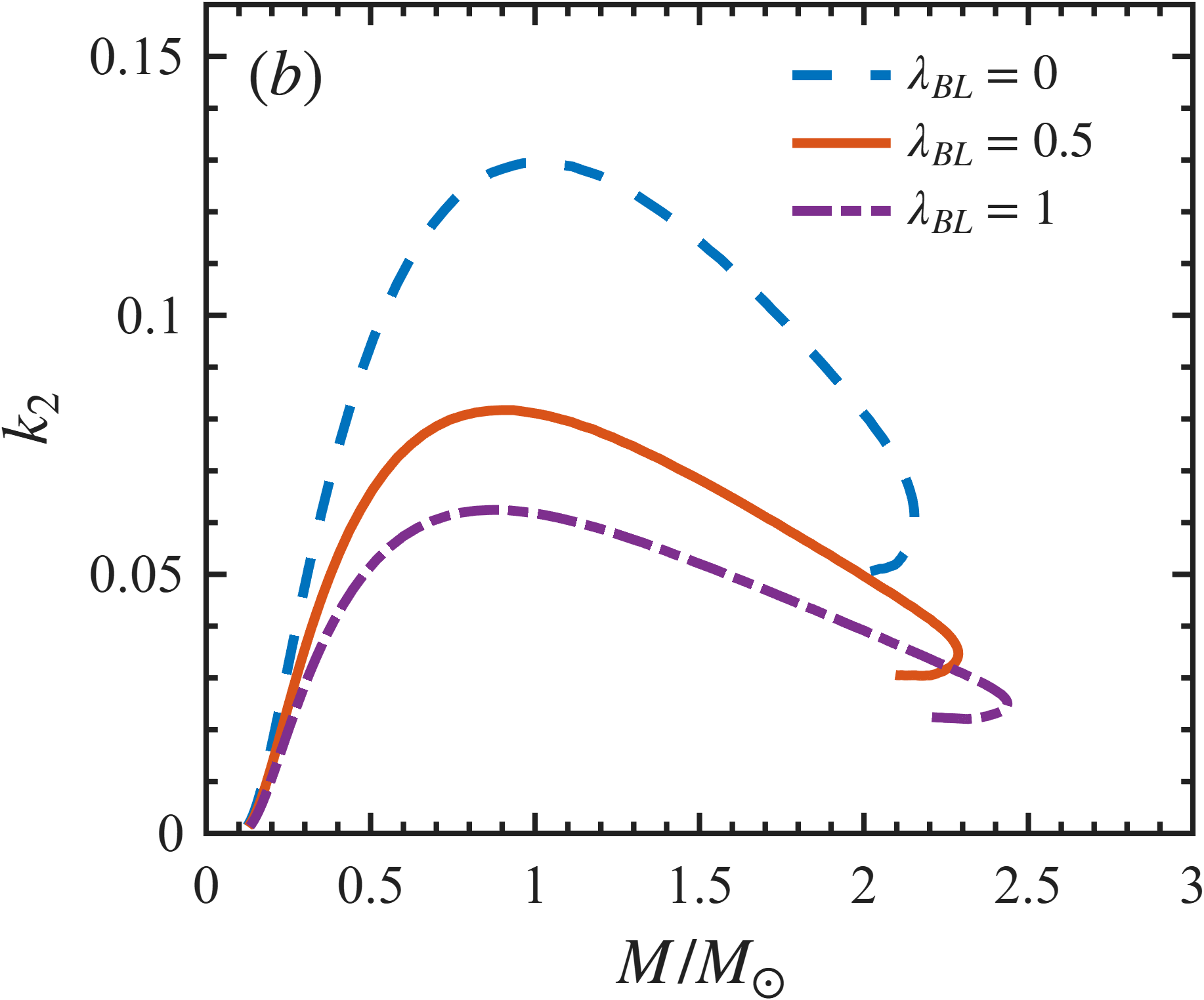}
		\label{fig:k2_with_sigma_anisotropy_h}
	\end{subfigure}
	\begin{subfigure}{0.48\textwidth}
		\centering
		\includegraphics[width=\textwidth]
		{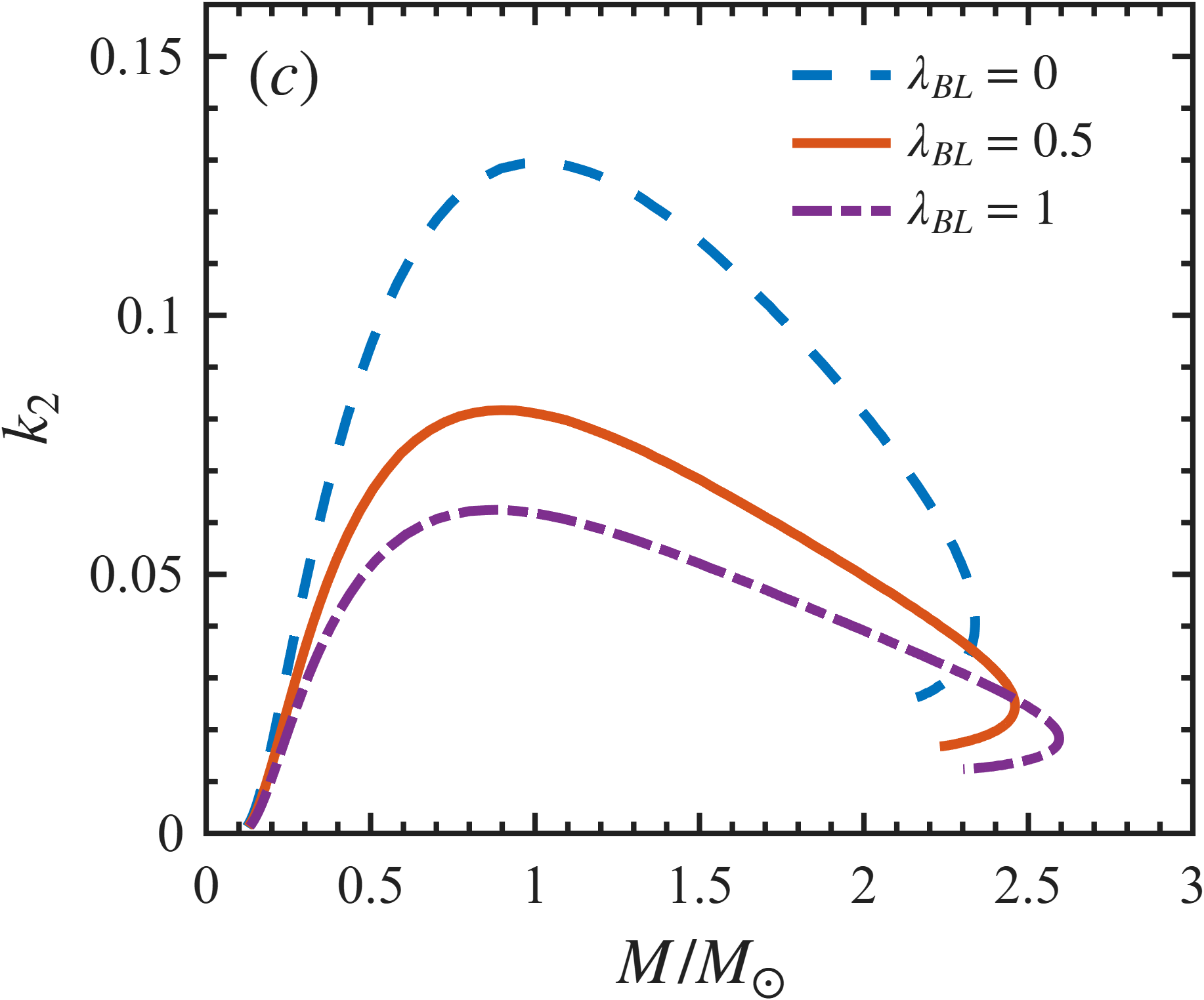}
		\label{fig:k2_with_sigma_anisotropy_d}
	\end{subfigure}
	\hfill
	\begin{subfigure}{0.48\textwidth}
		\centering
		\includegraphics[width=\textwidth]
		{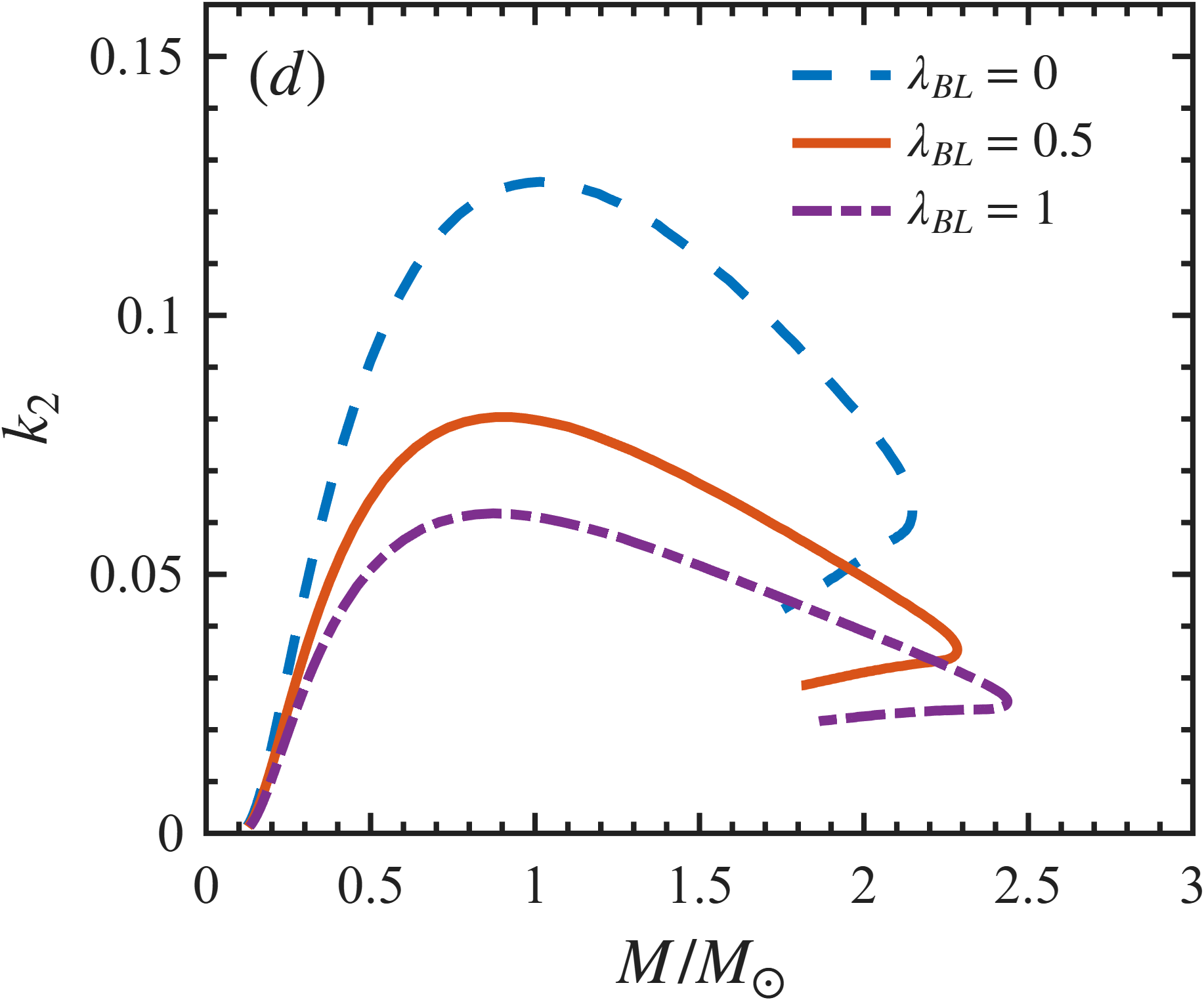}
		\label{fig:k2_without_sigma_anisotropy_hd}
	\end{subfigure}
	\caption{\raggedright Tidal Love number ($k_2$)
		as a function of neutron star mass ($M/M_\odot$), considering BL anisotropy parameters
		$\lambda_{\mathrm{BL}}=0,0.5,$ and $1$.
		Panels in the presence of scalar-cut potential  (a) nucleonic matter ($N$), (b) nucleonic matter with hyperons ($N+Y$), (c) nucleonic matter with $\Delta$ resonances ($N+\Delta$), and (d) nucleonic matter containing both hyperons and $\Delta$ resonances ($N+Y+\Delta$).}
	\label{fig:k2_h_anisotropy}
\end{figure}

The Love-number results in Figs.~\ref{fig:k2_anisotropy} and \ref{fig:k2_h_anisotropy} help explain these changes in $\Lambda$. Unlike the generally decreasing tidal deformability, $k_2$ first increases with stellar mass, reaches a maximum, and then decreases along the higher-mass portion of the sequence. This behavior reflects the changing internal density distribution and its response to an external quadrupolar field \cite{Hinderer:2009ca,Postnikov:2010yn}. The comparison between $\Lambda$ and $k_2$ also explains why a modest change in the Love number can accompany a much larger change in tidal deformability. At a fixed stellar mass, $\Lambda$ scales as $k_2R^5$, so an increase in radius amplifies the effect of an increase in $k_2$. At $M=1.4\,M_\odot$, increasing $\lambda_{\mathrm{BL}}$ from $0$ to $1$
reduces $k_2$ for all four compositions. For nucleonic matter, $k_2$ decreases from $0.0842$ to $0.0483$ without the scalar-cut and from $0.1162$ to $0.0540$ with the cut. At this mass, the spread across compositions is smaller than the change produced by anisotropy. The reduction in $k_2$ is consistent with the behavior discussed by Lopes and Das for Bowers--Liang anisotropic hybrid stars \cite{Lopes:2024wfk}. These results explain the decrease in $\Lambda_{1.4}$ seen in Figs.~\ref{fig:l_anisotropy} and \ref{fig:l_d_anisotropy} at fixed mass, $\Lambda$ is proportional to $k_2R^5$. In the present sequences, the decrease in $k_2$ with increasing $\lambda_{\mathrm{BL}}$ outweighs the increase in $R^5$, yielding a smaller $\Lambda_{1.4}$.

\begin{table}[!htbp]
	\squeezetable
	\centering
	\small
	\renewcommand{\arraystretch}{1.0}
	\setlength{\tabcolsep}{5pt}
	\caption{\raggedright Stellar properties for four baryonic composition at
		$\lambda_{\mathrm{BL}}=0$ and $1$. Panels (a) and (b) show results without and with the scalar-cut potential ($f_{s,core}=0.4$), respectively.}
	\label{tab:stellar_properties_sigma_comparison}
	\begin{tabular}{@{}lcrrrr@{}}
		\toprule
		Composition & $\lambda_{\rm BL}$ & $M_{\max}(R)$ & $k_{2,1.4}$ & $Z_{1.4}$ & $\Lambda_{1.4}$ \\
		\midrule
		\multicolumn{6}{@{}l}{\textbf{(a)}} \\[1pt]
		\multirow{2}{*}{$N$} & 0 & 1.844\,(11.280) & 0.0842 & 0.2116 & 545.37 \\
		& 1 & 2.031\,(11.644) & 0.0483 & 0.2005 & 383.25 \\
		\addlinespace[2pt]
		\multirow{2}{*}{$N+Y$} & 0 & 1.572\,(12.118) & 0.0856 & 0.2117 & 553.62 \\
		& 1 & 1.769\,(12.578) & 0.0485 & 0.2005 & 384.76 \\
		\addlinespace[2pt]
		\multirow{2}{*}{$N+\Delta$} & 0 & 1.762\,(11.866) & 0.0855 & 0.2116 & 554.27 \\
		& 1 & 1.964\,(12.090) & 0.0484 & 0.2004 & 384.73 \\
		\addlinespace[2pt]
		\multirow{2}{*}{$N+Y+\Delta$} & 0 & 1.558\,(12.255) & 0.0855 & 0.2116 & 553.57 \\
		& 1 & 1.757\,(12.672) & 0.0484 & 0.2005 & 384.77 \\
		\midrule
		\multicolumn{6}{@{}l}{\textbf{(b)}} \\[1pt]
		\multirow{2}{*}{$N$} & 0 & 2.345\,(13.839) & 0.1162 & 0.1806 & 1376.89 \\
		& 1 & 2.601\,(14.360) & 0.0540 & 0.1761 & 706.61 \\
		\addlinespace[2pt]
		\multirow{2}{*}{$N+Y$} & 0 & 2.154\,(14.409) & 0.1193 & 0.1809 & 1404.08 \\
		& 1 & 2.436\,(14.929) & 0.0545 & 0.1764 & 707.45 \\
		\addlinespace[2pt]
		\multirow{2}{*}{$N+\Delta$} & 0 & 2.338\,(13.806) & 0.1193 & 0.1810 & 1404.21 \\
		& 1 & 2.594\,(14.325) & 0.0545 & 0.1765 & 706.93 \\
		\addlinespace[2pt]
		\multirow{2}{*}{$N+Y+\Delta$} & 0 & 2.147\,(14.528) & 0.1161 & 0.1806 & 1376.23 \\
		& 1 & 2.436\,(15.017) & 0.0540 & 0.1761 & 707.20 \\
		\bottomrule
	\end{tabular}
\end{table}

\begin{figure}[htbp]
	\centering
	
	\begin{subfigure}{0.48\textwidth}
		\centering
		\includegraphics[width=\textwidth]
		{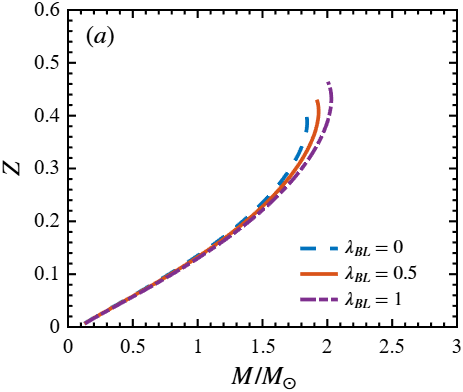}
		\label{fig:z_without_sigma_anisotropy}
	\end{subfigure}
	\hfill
	\begin{subfigure}{0.48\textwidth}
		\centering
		\includegraphics[width=\textwidth]
		{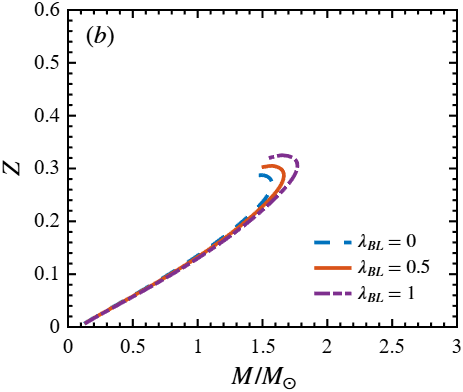}
		%		\caption{Without the scalar-cut.}
		\label{fig:z_without_sigma_anisotropy_h}
	\end{subfigure}
	\begin{subfigure}{0.48\textwidth}
		\centering
		\includegraphics[width=\textwidth]
		{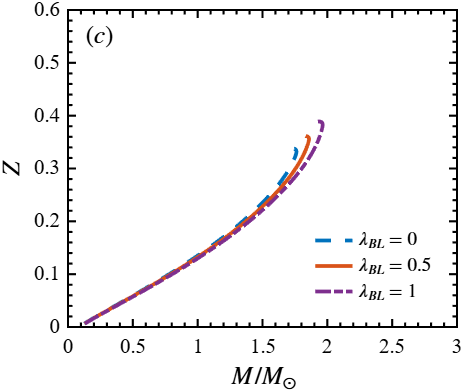}
		%		\caption{Without the scalar-cut.}
		\label{fig:z_without_sigma_anisotropy_d}
	\end{subfigure}
	\hfill
	\begin{subfigure}{0.48\textwidth}
		\centering
		\includegraphics[width=\textwidth]
		{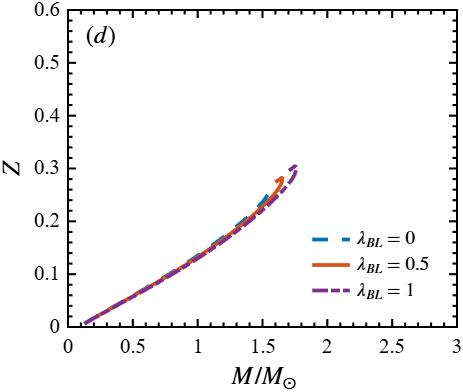}
		%		\caption{Without the scalar-cut.}
		\label{fig:z_without_sigma_anisotropy_hd}
	\end{subfigure}	
	
	\caption{\raggedright Surface gravitational redshift ($Z$)
		as a function of neutron star mass ($M/M_\odot$), considering BL anisotropy parameters
		$\lambda_{\mathrm{BL}}=0,0.5,$ and $1$.
		Panels in the absence of scalar-cut potential  (a) nucleonic matter ($N$), (b) nucleonic matter with hyperons ($N+Y$), (c) nucleonic matter with $\Delta$ resonances ($N+\Delta$), and (d) nucleonic matter containing both hyperons and $\Delta$ resonances ($N+Y+\Delta$).}
	\label{fig:z_anisotropy_without_sigma}
\end{figure}

\begin{figure}[htbp]
	\centering
	
	\begin{subfigure}[t]{0.48\textwidth}
		\vspace{0pt}
		\centering
		\includegraphics[width=\textwidth]
		{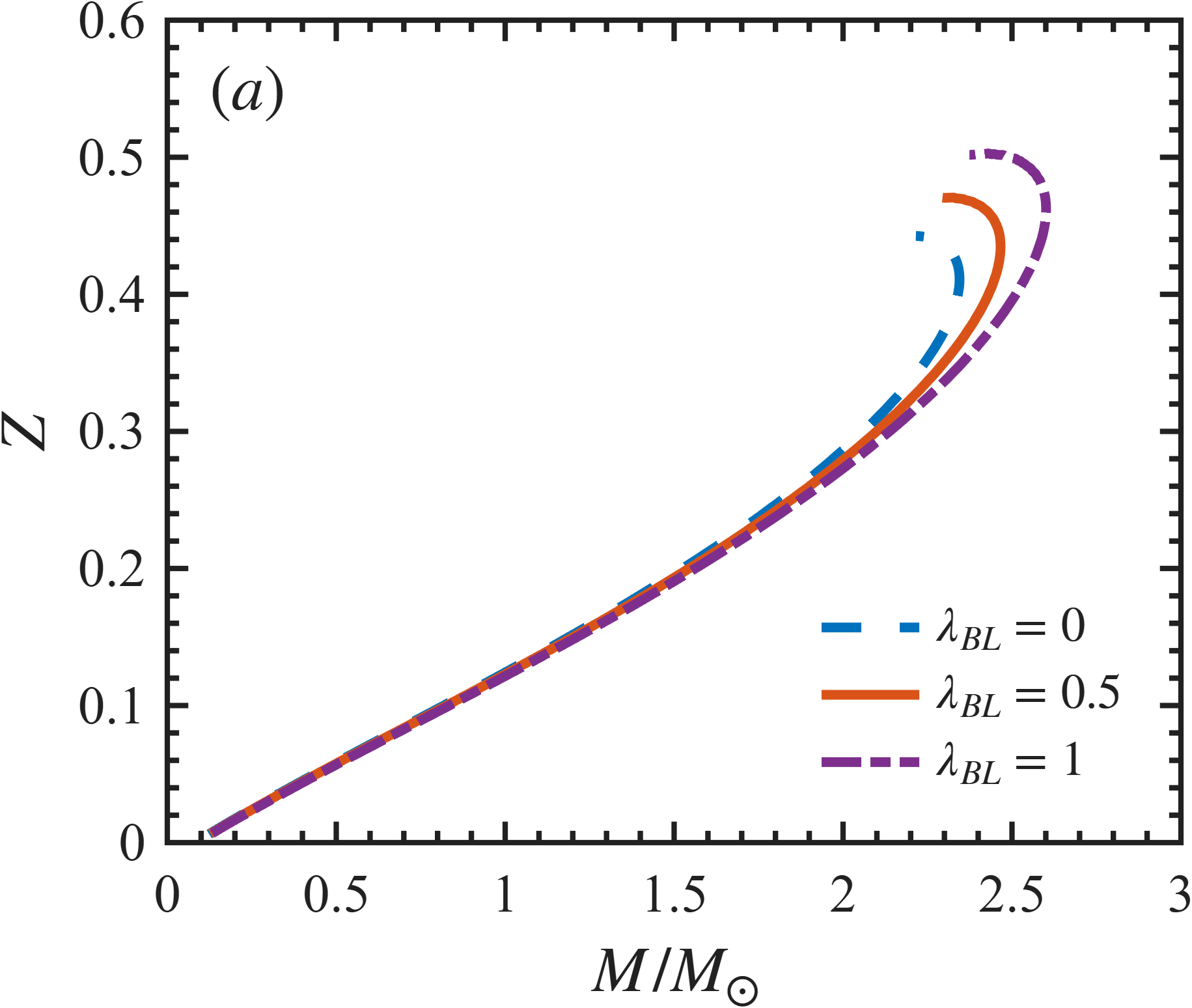}
	\end{subfigure}
	\hfill
	\begin{subfigure}[t]{0.48\textwidth}
		\vspace{0pt}
		\centering
		\includegraphics[width=\textwidth]
		{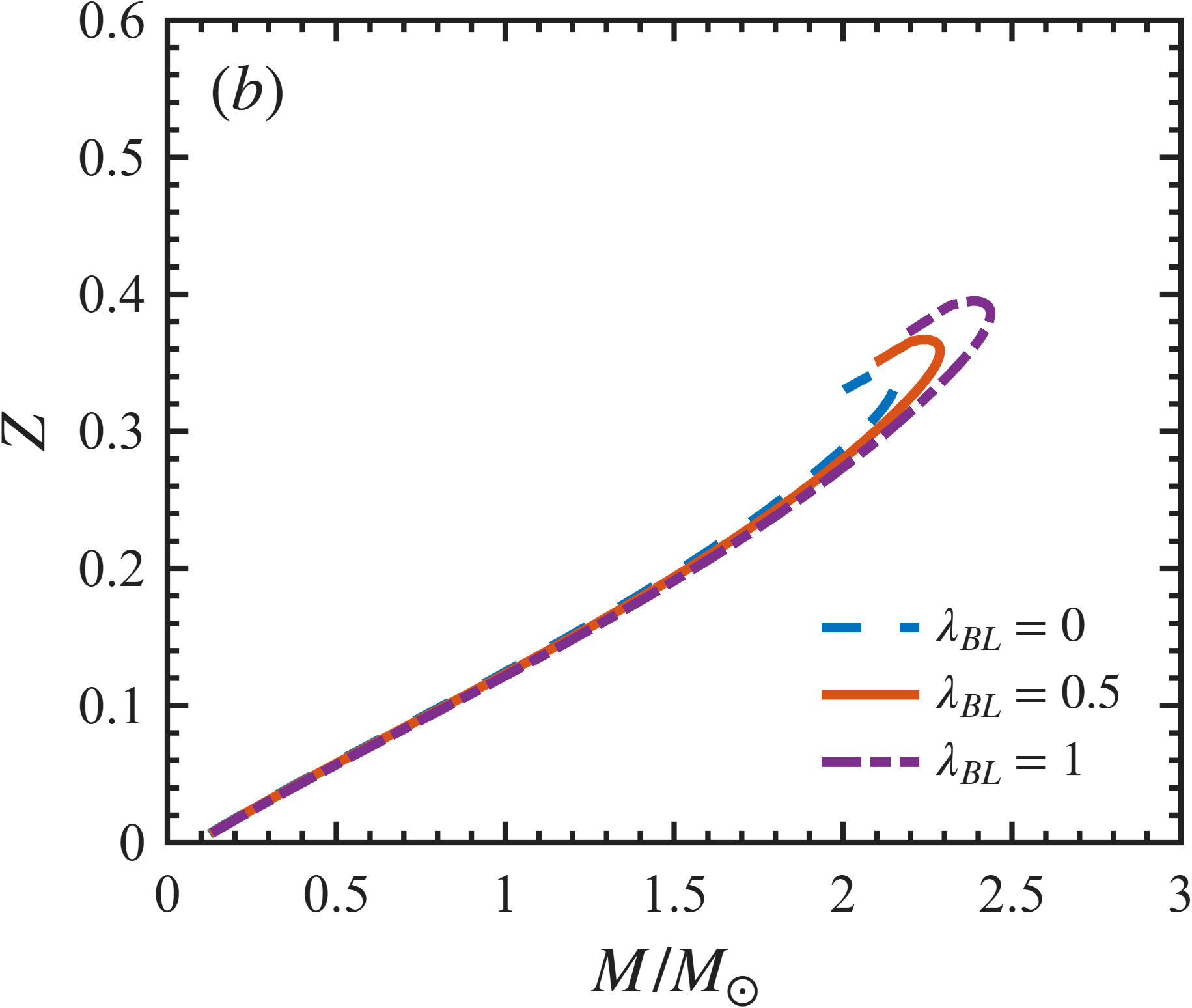}
		\label{fig:z_with_sigma_anisotropy_h}
	\end{subfigure}
	\par\medskip
	\begin{subfigure}[t]{0.48\textwidth}
		\vspace{0pt}
		\centering
		\includegraphics[width=\textwidth]
		{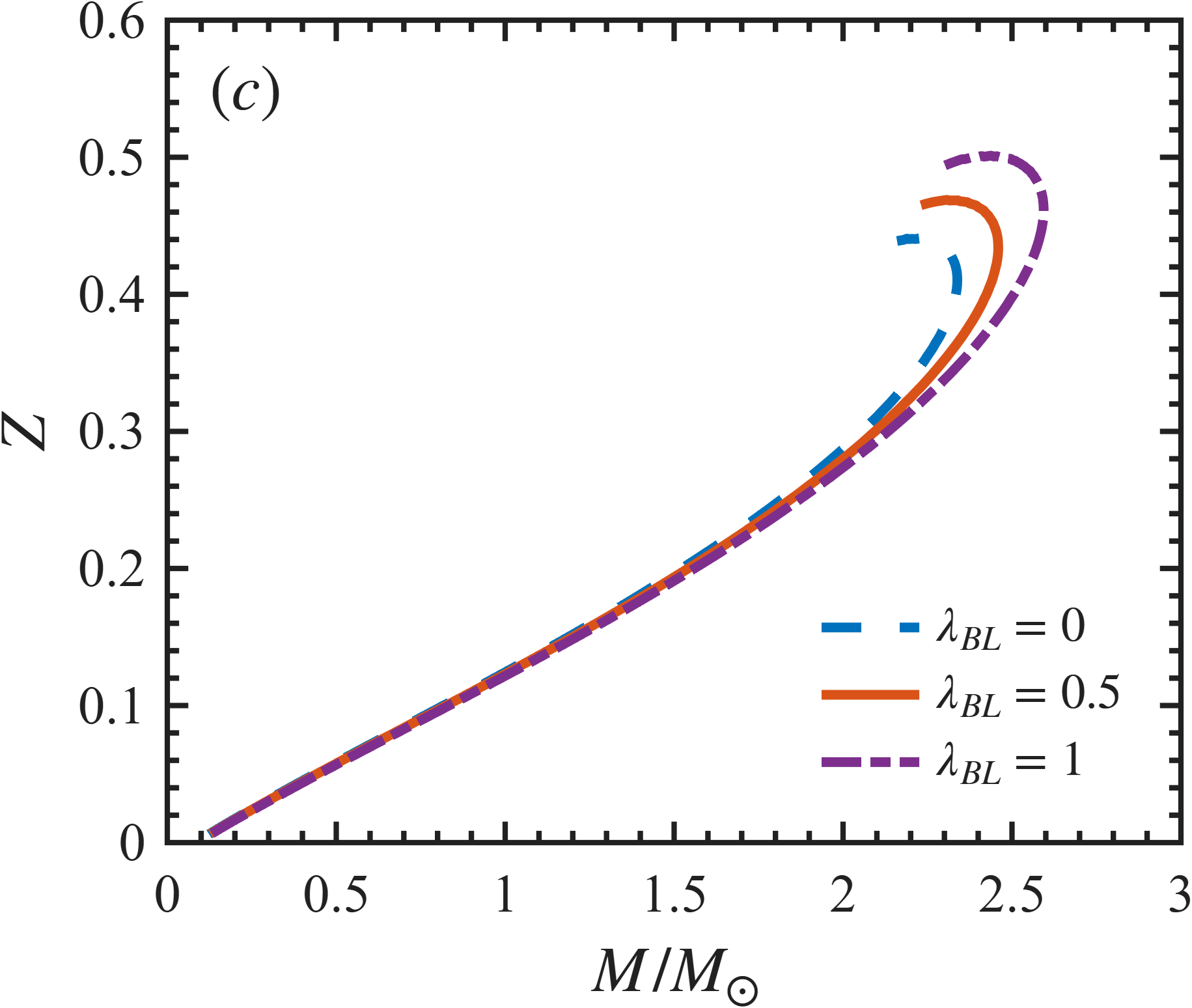}
		\label{fig:z_with_sigma_anisotropy_d}
	\end{subfigure}
	\hfill	\begin{subfigure}[t]{0.48\textwidth}
		\vspace{0pt}
		\centering
		\includegraphics[width=\textwidth]
		{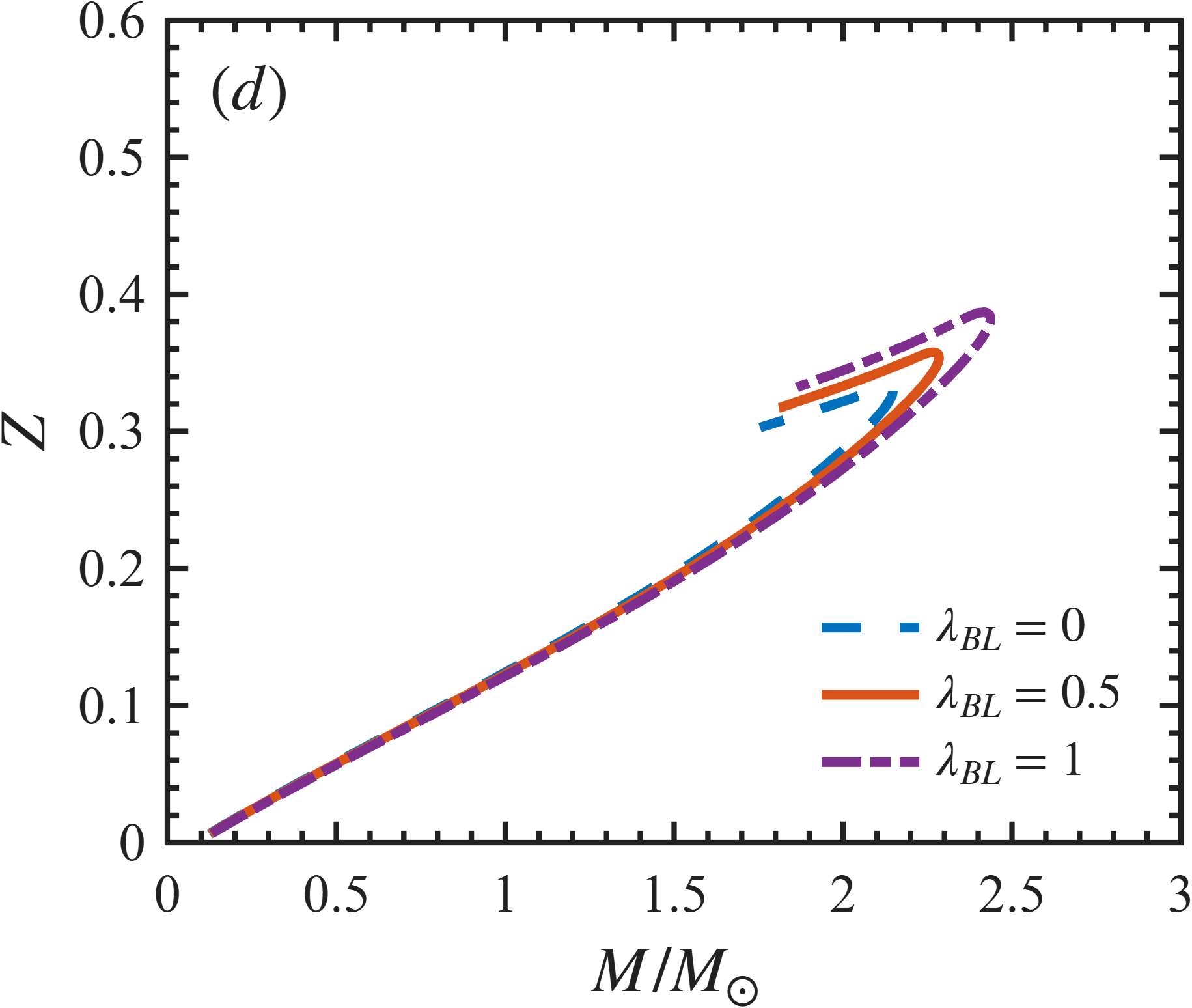}
		\label{fig:z_with_sigma_anisotropy_hd}
	\end{subfigure}
	
	\caption{\raggedright Surface gravitational redshift ($Z$)
		as a function of neutron star mass ($M/M_\odot$), considering BL anisotropy parameters
		$\lambda_{\mathrm{BL}}=0,0.5,$ and $1$.
		Panels in the presence of scalar-cut potential  (a) nucleonic matter ($N$), (b) nucleonic matter with hyperons ($N+Y$), (c) nucleonic matter with $\Delta$ resonances ($N+\Delta$), and (d) nucleonic matter containing both hyperons and $\Delta$ resonances ($N+Y+\Delta$).}
	\label{fig:z_with_sigma_anisotropy}
\end{figure}

	Figures~\ref{fig:z_anisotropy_without_sigma} and \ref{fig:z_with_sigma_anisotropy} provide a complementary view through the surface gravitational redshift. For a static, spherically symmetric star, $Z=(1-2C)^{-1/2}-1$, so the redshift depends directly on compactness. At the same mass, a larger radius gives a smaller redshift. At $1.4\,M_\odot$, increasing anisotropic parameter $\lambda_{\mathrm{BL}}$ from $0$ to $1$ lowers $Z$ for all four compositions. For nucleonic matter,	$Z_{1.4}$ decreases from $0.2116$ to $0.2005$ without the scalar-cut and from $0.1806$ to $0.1761$ with the inclusion of scalar-cut. At either value of $\lambda_{\mathrm{BL}}$, introducing the cut lowers $Z_{1.4}$, consistent with a larger radius at the same mass.
	The spread in $Z_{1.4}$ across the four compositions is small compared with the change introduced by the cut. The nucleonic panels show a different ordering when the sequences are compared at their respective mass maxima. As	$\lambda_{\mathrm{BL}}$ increases, the mass maximum occurs at a	higher mass and a higher redshift. This comparison samples a different mass on each sequence. The redshift at the mass maximum	is read at the mass turning point, which is especially clear in 	Fig.~\ref{fig:z_with_sigma_anisotropy}. The comparison with Figs.~\ref{fig:l_anisotropy} and \ref{fig:l_d_anisotropy} shows why redshift and tidal deformability
	respond differently to changes in stellar structure. At $1.4\,M_\odot$, increasing $\lambda_{\mathrm{BL}}$ lowers the compactness, as indicated by the decrease in $Z$. This increases	the factor $C^{-5}$ in $\Lambda=(2/3)k_2C^{-5}$. The simultaneous reduction in $k_2$ is large enough that $\Lambda_{1.4}$ also decreases. Related connections between anisotropy, compactness, and tidal observables have been explored in previous studies \cite{Das:2023jtj,Lopes:2024wfk,Maselli:2013mva}.

\section{\label{conc} Conclusion }

In this work, we have investigated the combined effects of baryonic composition, scalar-cut potential, and pressure anisotropy on neutron-star properties within the chiral SU(3) hadronic mean-field model. The equation of state was constructed under charge neutrality and $\beta$ equilibrium for cold dense matter including baryonic compositions nucleonic matter, nucleonic matter with hyperons, nucleonic matter with $\Delta$ resonance, and nucleonic matter containing both hyperons and $\Delta$ resonance. The Bowers–Liang prescription was employed to investigate the effect of anisotropic pressure on stellar configurations derived from these EoSs.
The results show that the particle composition and scalar-field evolution influence the high-density EoS and the resulting stellar structure. Without the scalar-cut, additional baryonic degrees of freedom generally softens the EoS and lower the maximum supported mass. The maximum mass of isotropic configurations decreases from $1.844 M_\odot$ for nucleonic matter to $1.558 M_\odot$ for matter containing both hyperons and $\Delta$ resonances. The scalar-cut restricts the high density evolution of the scalar fields through their contributions to the baryon effective mass. The suppression of scalar field evolution at supranuclear densities stiffens the EoS and delays the appearance of $\Delta$ resonances. Consequently, the differences between configurations with and without $\Delta$ degrees of freedom become smaller over a substantial part of the stellar sequences. In the presence of the scalar-cut potential, all four isotropic configurations support maximum masses exceeding $2 M_\odot$, demonstrating the effectiveness of the scalar-cut mechanism. 

Pressure anisotropy modifies stellar structure through a mechanism different from EoS stiffening. Here an excess of tangential over radial pressure provides additional outward support without changing the underlying thermodynamic EoS. Increasing the Bowers–Liang anisotropy parameter systematically enhances the maximum gravitational mass for all the compositions considered. In the presence of the scalar-cut potential, the maximum mass increases from $2.345$ to $2.601 M_\odot$ for nucleonic matter and from $2.147$ to $2.436 M_\odot$ for matter containing both hyperons and $\Delta$ resonances. These results demonstrate that the combined effects of high-density EoS stiffening and anisotropic pressure support can substantially increase the maximum mass of neutron stars, even in the presence of additional baryonic degrees of freedom.

At the canonical mass of $1.4 M_\odot$, the scalar-cut potential increases the Love number and the dimensionless tidal deformability, and pressure anisotropy reduces both quantities. For nucleonic matter, increasing the anisotropy parameter reduces the canonical tidal deformability from $545.37$ to $383.25$ without the scalar-cut potential and from $1376.89$ to $706.61$ in its presence.  Both the scalar-cut potential and positive pressure anisotropy reduce the surface gravitational redshift at the canonical mass. The variations in these observables induced by the scalar-cut potential and pressure anisotropy are more pronounced than those arising from differences in baryonic composition at this mass.

An important implication of the present investigation is that an increase in the maximum gravitational mass does not necessarily imply an increase in tidal deformability. Positive pressure anisotropy provides additional outward support against gravity, enabling neutron stars to sustain larger gravitational masses. However, anisotropy also modifies the internal stellar structure and its quadrupolar tidal response. Although the increase in the canonical radius favors a larger tidal deformability through its inverse fifth-power dependence on compactness, the accompanying reduction in the tidal Love number dominates this effect, resulting in a net decrease in $\Lambda_{1.4}$.
Although the scalar-cut potential and positive pressure anisotropy produce similar enhancements in the maximum supported mass, their contrasting effects on the tidal response provide a potential means of distinguishing their respective contributions. The relatively large canonical tidal deformability obtained with the scalar-cut potential also emphasize that reproducing the observed masses of heavy pulsars alone is insufficient to establish the astrophysical viability of an EoS. Simultaneous consideration of mass, radius, and gravitational-wave tidal constraints is therefore essential for assessing the allowed modifications of the high-density scalar sector and the magnitude of pressure anisotropy. Comparing maximum masses, radii, and tidal deformability can help to see the effect of additional baryonic degrees of freedom, EoS stiffening by scalar field evolution, and pressure anisotropy.

\section{Acknowledgments}
Authors sincerely acknowledge the support towards this work from the Ministry of Science
and Human Resources (MHRD), Government of India via Institute fellowship under the
National Institute of Technology Jalandhar. A.K. sincerely acknowledges the Science and Engineering Research Board, Anusandhan National Research Foundation (ANRF), Government of India for the research project under the scheme SERB-Core Research Grant Scheme (Ref No. CRG/2023/000557). 

\clearpage
\section{\label{ref} Refrences }
\bibliographystyle{apsrev4-2} 
\bibliography{Ref1}

\end{document}